\documentclass[12pt]{article}
\usepackage[utf8]{inputenc}
\usepackage[T1]{fontenc}
\usepackage{lmodern}
\usepackage{amsmath,amssymb,amsfonts,amsthm,bm}
\usepackage{geometry}
\usepackage{array,tabularx}
\usepackage{graphicx,float,caption,subcaption}
\usepackage{rotating,pdflscape}
\usepackage{setspace}
\usepackage[authoryear,round]{natbib}
\usepackage{titlesec}
\usepackage{hyperref}

\renewcommand{\thesection}{\Roman{section}}
\renewcommand{\thesubsection}{\thesection.\Alph{subsection}}

\titleformat{\section}[block]
  {\normalfont\normalsize\scshape\filcenter}{\thesection.}{.5em}{}
\titleformat{\subsection}[block]
  {\normalfont\fontsize{11pt}{13.6pt}\selectfont\scshape\filcenter}{\thesubsection.}{.5em}{}
\titleformat{\paragraph}[runin]
  {\normalfont\normalsize\itshape}{}{0pt}{}
\titlespacing*{\section}{0pt}{2ex plus 1ex minus .2ex}{1ex plus .2ex}
\titlespacing*{\subsection}{0pt}{1.5ex plus .5ex minus .2ex}{.7ex plus .2ex}
\titlespacing*{\paragraph}{0pt}{1ex plus .5ex minus .2ex}{.5em}

\hypersetup{hypertexnames=false,
  colorlinks=true,
  linkcolor=blue,
  citecolor=blue,
  urlcolor=blue}
\AtBeginDocument{%
  \setlength{\abovedisplayskip}{8pt plus 2pt minus 3pt}%
  \setlength{\belowdisplayskip}{8pt plus 2pt minus 3pt}%
  \setlength{\abovedisplayshortskip}{3pt plus 2pt}%
  \setlength{\belowdisplayshortskip}{5pt plus 2pt minus 2pt}%
}

\newtheoremstyle{paperresult}
  {7pt plus 2pt minus 1pt}{7pt plus 2pt minus 1pt}
  {\itshape}{}{\normalfont\scshape}{}{.5em}
  {\thmname{#1}\thmnumber{ #2}.\thmnote{ {\normalfont(#3)}}}
\theoremstyle{paperresult}
\newtheorem{theorem}{Theorem}
\newtheorem{proposition}{Proposition}
\newtheorem{corollary}{Corollary}
\newtheorem{definition}{Definition}

\newtheoremstyle{paperexample}
  {7pt plus 2pt minus 1pt}{7pt plus 2pt minus 1pt}
  {\normalfont}{}{\normalfont\scshape}{}{.5em}
  {\thmname{#1}\thmnumber{ #2}.\thmnote{ {\normalfont(#3)}}}
\theoremstyle{paperexample}
\newtheorem{example}{Example}
\newcommand{\continuedexamplelabel}{}
\newtheorem*{exampleagain}{\continuedexamplelabel}
\newenvironment{continuedexample}[2]{%
  \renewcommand{\continuedexamplelabel}{Example~\ref{#1}}%
  \begin{exampleagain}[#2]%
}{\end{exampleagain}}

\newcommand{\exampleqed}{\unskip\nobreak\hfill\quad\hbox{$\blacktriangle$}}
\providecommand{\func}[1]{\operatorname{#1}}
\providecommand{\limfunc}[1]{\operatorname*{#1}}

\begin{document}

\title{On Nonlinear Eigenvalue Methods \\
for Estimation and Identification-Robust Inference \\
in Moment Restriction Models\thanks{%
This paper builds on the MA dissertation of Guilherme Exel, written in
collaboration with Luan Borelli under the supervision of Marcelo J. Moreira.
Both the original results of the dissertation and the additional theoretical
results incorporated into the present manuscript were derived without AI
assistance. A complete draft incorporating these additional results was ready
by October 14, 2026. The present manuscript is the result of
a collaboration among all four authors. It expands and supersedes
\citet{exel2024global}. In preparing the present manuscript, we used ChatGPT
and Codex to assist with revisions to the exposition, proof checking, and
numerical implementation. We take full responsibility for the contents of the
paper. We thank Whitney Newey, Gustavo Schlemper, and Miguel Troppmair for
helpful comments.}}
\newcommand{\authoremail}[1]{\footnotesize\href{mailto:#1}{#1}}
\newcommand{\emailrow}[2]{}
\newcommand{\showemailrow}[2]{\\{\authoremail{#1}} & {\authoremail{#2}}}
\newcommand{\paperauthors}{%
  \begingroup
  \setstretch{1}%
  \begin{tabular}[t]{@{}c@{\hspace{2em}}c@{}}
    Luan Borelli & Guilherme Exel\\
    {\small UC Berkeley} & {\small Northwestern University}%
    \emailrow{borelli@berkeley.edu}{gexel@u.northwestern.edu}\\[6pt]
    Marcelo J. Moreira & Mahrad Sharifvaghefi\\
    {\small FGV EPGE} & {\small University of Pittsburgh}%
    \emailrow{mjmoreira@fgv.br}{sharifvaghefi@pitt.edu}
  \end{tabular}%
  \endgroup}
\author{\let\emailrow\showemailrow\paperauthors}
\date{December 22, 2026}
\makeatletter
\renewcommand{\@maketitle}{%
  \setstretch{1}%
  \vspace*{2pt}%
  \noindent\begin{minipage}{\linewidth}
    \centering
    {\fontsize{17.28pt}{22pt}\selectfont
     \renewcommand{\@makefnmark}{\textsuperscript{\ensuremath{\@thefnmark}}}%
     \@title\par}
    \vspace{17pt}
    {\normalsize\@author\par}
    \vspace{12pt}
    {\normalsize\@date\par}
  \end{minipage}\par
  \vspace{15pt}%
}
\makeatother
\maketitle
\renewcommand{\abstractname}{\normalfont\scshape Abstract}
\begin{abstract}
\begingroup
\spaceskip=.30em plus .16em minus .11em\relax
\looseness=-1\relax
\noindent
Despite its attractive theoretical properties, the continuously updating
estimator (CUE) of \citet{hhy} has seen limited use in applications of the
generalized method of moments. One potential reason is that, even under
simple linear moment restrictions, its nonconvex criterion can exhibit
highly irregular behavior and multiple local extrema that make conventional
optimization methods unreliable. These difficulties are particularly
consequential in settings with many weakly identifying moment conditions
and heteroskedasticity, precisely where this estimator is most attractive. Building on
a generalized empirical likelihood representation, we obtain a nonlinear
eigenvalue characterization of the CUE. For linear and polynomial moment
restrictions, this characterization yields a fast and reliable estimation
procedure that is analytical up to the computation of eigenvalues. We
further show how related eigenvalue characterizations allow us to construct
weak-identification-robust confidence sets, including disconnected or
unbounded sets, by inverting either the Anderson--Rubin or the Lagrange
multiplier statistic.\par
\endgroup


\end{abstract}

\clearpage

\section{Introduction}

Since its introduction by \citet{hansen82}, the generalized method of
moments (GMM) has become a cornerstone of econometrics. Its appeal lies in
its ability to accommodate a wide range of models in a semiparametric
framework, without requiring a complete specification of the distribution of
the data. %
The starting point is a set of unconditional population moment~restrictions
\begin{equation}
\mathbb{E}[g(w_{i},\theta _{0})]=0,  \label{eq:0}
\end{equation}%
at the true parameter value $\theta _{0}\in \Theta \subseteq \mathbb{%
R}^{d}$, where $g(w_{i},\theta )\in \mathbb{R}^{r}$ is a known vector of
moment functions. We take $w_1,\ldots,w_n$ to be i.i.d.\ observations of a data vector $w$.\footnote{We note, however, that the methods developed in this paper are not inherently
restricted to independent observations. With dependent observations, the
eigenvalue characterization remains applicable under an appropriate
continuously differentiable, positive-definite long-run covariance estimator.}
A GMM estimator is then defined as
\begin{equation}
\widehat{\theta }\in \limfunc{argmin}_{\theta \in \Theta }\frac{1}{2}\bar g%
(\theta )^{\prime }\widehat{W}\bar g(\theta ),  \label{eq:1}
\end{equation}%
where $\bar g(\theta )=n^{-1}\sum_{i}g_{i}(\theta )$, $g_{i}(\theta
)=g(w_{i},\theta )$, and $\widehat{W}$ is a positive definite weighting
matrix chosen by the researcher, with $\widehat{W}\xrightarrow{p}W$ for
some positive definite matrix $W$. While consistency holds for any such $%
\widehat{W}$ under standard regularity conditions, asymptotic efficiency
within this class is attained by the \textit{optimal weighting matrix} $%
W=\Omega (\theta _{0})^{-1}$, where
\begin{equation}
\Omega (\theta _{0})=\mathbb{E}\left[ g_{i}(\theta _{0})g_{i}(\theta
_{0})^{\prime }\right]  \label{eq:trueS}
\end{equation}%
is the covariance matrix of $g_{i}(\theta _{0})$ and hence the asymptotic
variance of $\sqrt{n}\,\bar g(\theta _{0})$. Its sample analogue is
$\widehat\Omega(\theta_0)$, where for each $\theta\in\Theta$ we define
\begin{equation}
\widehat\Omega(\theta)=\frac1n\sum_{i=1}^n g_i(\theta)g_i(\theta)'.
\label{eq:hetS}
\end{equation}

The use of the optimal weighting matrix introduces the complication that $%
\widehat{\Omega }(\theta _{0})$ depends on the very same unknown parameter
value $\theta _{0}$ the researcher wishes to estimate.
To deal with this problem, one approach is to obtain a preliminary
consistent estimator $\widetilde{%
\theta }$ by setting $\widehat{W}$ to a fixed
positive definite matrix (commonly, the identity matrix). The parameter is
then estimated a second time with $\widehat{W}=\widehat{\Omega }\left( \widetilde{%
\theta }\right) ^{-1}$. This is known as the \textit{two-step} GMM
estimator.
A second alternative is to continue
beyond the second step. Starting with $\widetilde\theta^{(1)}=\widetilde\theta$,
one updates the weighting matrix at step $k+1$ using the estimate from step
$k$, setting $\widehat W^{(k+1)}=\widehat\Omega\left(\widetilde\theta^{(k)}\right)^{-1}$
until convergence or a prescribed number of iterations. This is known as
the \textit{iterated} GMM estimator.

Finally, a third alternative is to
leave $\widehat\Omega$ as a function of $\theta$ and minimize
\begin{equation*}
\widehat Q(\theta)=\frac{1}{2}\bar g(\theta)'\widehat\Omega(\theta)^{-1}\bar g(\theta),
\end{equation*}
updating the moments and their weighting matrix simultaneously. This is
known as the \textit{continuously updating} GMM estimator (CUE) of %
\citet{hhy}.

Despite the apparent similarity of these three GMM estimators and their
asymptotic equivalence under a standard asymptotic regime, their
higher-order and many-moment properties can differ substantially. %
\citet{neweysmith2004} show that CUE belongs to the broader generalized
empirical likelihood (GEL) class of estimators, whose higher-order bias
excludes the component arising from correlation between the moment functions
and their Jacobian, an important source of bias for two-step GMM.
In a linear instrumental variables (IV) model, the continuously updating
estimator with the optimal weighting matrix estimated under homoskedasticity
specializes to the
limited information maximum likelihood (LIML) estimator of \citet{AR49},
whose favorable many-instrument properties were established by
\citet{Bekker}.

The CUE criterion also plays several important roles in inference.
Evaluated at a hypothesized parameter value $\theta$ and scaled by $2n$,
it gives the $S$ statistic of \citet{stockwright2000}. With a fixed number
of correctly specified moments, they show that tests and confidence sets
based on this statistic remain asymptotically valid under weak
identification, even in the presence of heteroskedasticity. This
generalizes the Anderson–Rubin (AR) approach to inference \citep{AR49}.
Related methods allowing for nonlinear moments or heteroskedasticity are
developed by \citet{klein} and \citet{moreiramoreira2019}. The minimum of
the $S$ statistic over $\theta$ gives the $J$ statistic for
overidentifying restrictions and, in linear IV models, enters the computation
of the conditional likelihood ratio (CLR) test, whose favorable power
properties are studied by \citet*{moreirariddersharifvaghefi2026}.

In spite of its attractive properties, the CUE has seen limited use in
practice. One potential reason is the difficulty of minimizing its nonconvex
criterion. Even when the moment functions are linear, the dependence of the
weighting matrix on $\theta$ generally results in the loss of the quadratic
structure that characterizes the criterion of fixed-weight GMM estimators.
Local search algorithms may therefore be sensitive to starting values,
converge to local rather than global minima, or have difficulty converging
over flat sections of the criterion.

These difficulties were already apparent in the original work of
\citet{hhy}, who report evaluating the criterion over a grid to check whether
unusually large parameter estimates resulted from the search algorithm
drifting toward an asymptote. \citet{imbspajo} also report convergence
problems for CUE in simulations and caution that the criterion function can
have multiple local minima. The recent textbook of %
\citet{hansen2022econometrics} likewise emphasizes the computational
difficulty of minimizing the CUE criterion function and observes that it is
not commonly employed in applications.

The consequences of these difficulties can extend well beyond point
estimation. \citet{moreirasharifvaghefidiscrete2026}, for instance, show
that approximating the global minimum of the CUE criterion by grid
search can substantially distort the size and power of the CLR test. Such
distortions arise even when employing the same grid shown by
\mbox{\citet{moreirasharifvagheficorrection2026}} to perform well in the
simulation designs of \citet{andrewsmikusheva2016}.

In this paper, we develop an eigenvalue-based approach to CUE estimation and
inference. Building on the quadratic GEL representation of CUE studied by
\citet{neweysmith2004}, we express its first-order conditions as a
\textit{nonlinear multiparameter eigenvalue problem}
\citep[see][]{hochstenbachplestenjak2020}. For linear and polynomial moment
restrictions, this characterization yields fast and reliable methods that
replace direct numerical search over the criterion with eigenvalue
computations. In the linear case, the nonlinear eigenvalue problem reduces
to a \textit{quadratic} eigenvalue problem that admits an \textit{exact}
linearization (see \citealp{tisseurmeerbergen2001}, and
\citealp{linearizations}). More generally, polynomial moment restrictions
yield a \textit{polynomial} eigenvalue problem \citep{graftownsend2025} that
likewise admits an exact linearization \citep{mackeyetal2006}.

Our formulation yields an estimation procedure that is analytical up to
the computation of eigenvalues, with a single eigenvalue computation
simultaneously recovering \textit{all} critical points of the CUE criterion
and hence its global minimum whenever it is attained. We further show how
related eigenvalue characterizations allow us to construct
weak-identification-robust confidence sets for scalar parameters by
inverting either the AR or the Lagrange multiplier (LM) statistic. In
either case, the entire confidence set, even when disconnected or
unbounded, can likewise be obtained through a single eigenvalue computation without
first computing a CUE estimate.

For linear and polynomial moment restrictions, off-the-shelf
implementations are available for both estimation and inference. Scalar
problems can be handled by the QZ algorithm of \citet{QZ}, while
multivariate problems require specialized multiparameter eigensolvers such
as those implemented in \citet{multipareig}. For general nonlinear moment
restrictions, although available implementations are more limited, our
characterization still allows us to draw on a growing literature on
numerical methods for nonlinear eigenvalue problems (see, e.g.,
\citealp{guetteltisseur2017}, \citealp{guettelkressnervandereycken2024},
and \mbox{\citealp{graftownsend2026}}).

\begingroup
\clubpenalty=10000
Our work is closely related to a recent literature on algebraic methods for
estimation and inference in linear IV settings.
\citet*{moreiraneweysharifvaghefi2026} show that the CUE criterion in
these models can be expressed as a ratio of polynomials. With one
endogenous regressor, they characterize its global minimum by comparing
criterion values at the real roots of a polynomial and at infinity.
\citet{moreiraschlemper2026} exploit a similar idea for inference,
recovering all components of AR and LM confidence sets by solving
polynomial inequalities. They also employ Chebyshev approximations to
construct CLR confidence sets.\par
\endgroup

The connection with our approach is close since the roots of
a polynomial can themselves be computed as eigenvalues. In the original
work on which this paper is based, \citet{exel2024global} showed, however,
that nonlinear eigenvalue characterizations of CUE estimation and AR
inversion can be obtained directly, without first expressing the criterion
or its first-order conditions in terms of scalar polynomials. Building on
this idea, we construct the eigenvalue problems directly from the sample
moments, their estimated covariance matrix, and their derivatives. This
allows us to extend the analysis naturally beyond the linear IV case to
GMM settings with general nonlinear moment restrictions
and to accommodate both AR and LM inference within the same framework.

Recent work illustrates the usefulness of nonlinear eigenvalue methods for
other testing problems. \citet*{kasenallyguanwindmeijer2026} apply the
eigenvalue method of \citet{exel2024global} to construct AR confidence
sets in two-sample IV models. \citet*{gocmenrensun2026} employ the
quadratic eigenvalue characterization of AR level crossings derived in
\citet[Section~3.4]{exel2024global} to test overidentifying restrictions
in linear IV models with one endogenous regressor. In particular, they
exploit the fact that, whenever the minimum is attained, the $J$ test
rejects if and only if the AR confidence set at the same cutoff is empty,
thereby dispensing with the need to compute a CUE estimate.

This paper is structured as follows. Section~\ref{sec:cue} presents the CUE
criterion
and its GEL representation.
Section~\ref{sec:nep} develops the nonlinear eigenvalue characterizations
for estimation and inference. \mbox{Sections}~\ref{sec:linear}
and~\ref{sec:poly} specialize these results to linear and polynomial moment
restrictions, respectively. Section~\ref{sec:conclusion} concludes. All proofs
are collected in Section~S-1 of the~\mbox{online supplement}.

\newpage
\section{The Continuously Updating Estimator}

\label{sec:cue}

Throughout, assume that each $g_i(\theta)$ is continuously
differentiable on $\mathbb{R}^{d}$, and that $\widehat{\Omega }%
(\theta )$ is positive definite for every $\theta \in \Theta $. The
continuously updating estimator $\widehat{\theta }\in \mathbb{R}^{d}$
minimizes
\begin{equation}
\widehat{Q}(\theta )=\frac{1}{2}\bar g\left( \theta \right) ^{\prime }\widehat{%
\Omega }(\theta )^{-1}\bar g\left( \theta \right),  \label{eq:obj}
\end{equation}%
where $\widehat{\Omega }(\theta )$ is the uncentered second-moment matrix of
the moment functions, as in \eqref{eq:hetS}.\footnote{%
Here, we use the inverse sample second-moment matrix as the weighting
matrix, a natural choice under the i.i.d. sampling framework maintained
here for simplicity. The nonlinear eigenvalue characterization is not
tied to this particular choice, however. More generally, it applies to any
continuously differentiable, positive-definite covariance estimator,
including heteroskedasticity and autocorrelation consistent (HAC)
estimators, such as the Newey--West estimator with lag weights held
fixed as $\theta$ varies.}

\looseness=1
Despite its apparent similarity to two-step and iterated GMM, the
CUE is obtained from a substantially different
criterion function and can be considerably more challenging to compute. In each
minimization step of two-step and iterated GMM, the weighting matrix is held
fixed as $\theta$ varies. Thus, when the moment functions are linear in $%
\theta$, the resulting criterion is a \textit{convex} quadratic function.
The CUE, on the other hand, loses this quadratic structure even in simple
linear settings. In fact, due to its dependence on $\theta$ through the
weighting matrix, the CUE criterion is bounded above on its domain and
therefore can \textit{never} be convex on $\mathbb{R}^d$, unless it is
constant (see Proposition~S.1 in Section~S-1
of the online supplement for~a~proof).

To make the computational challenges of CUE-based estimation and inference
concrete, it is useful to consider the following running example.

\begin{example}[Linear IV]
\label{ex:iv} Consider the linear IV model
\begin{equation*}
Y_{i}=D_{i}^{\prime }\theta _{0}+U_{i},\qquad D_{i}=\Pi _{0}^{\prime
}Z_{i}+V_{i},\qquad i=1,\ldots ,n,
\end{equation*}%
where $Y_{i}$ and $U_{i}$ are scalars, $D_{i},V_{i}\in \mathbb{R}^{d}$, $%
Z_{i}\in \mathbb{R}^{r}$ is a vector of instruments, and $\theta _{0}\in
\Theta \subseteq \mathbb{R}^{d}$. We allow the $d$ regressors in $D_{i}$ to
be endogenous, but impose the orthogonality conditions $\mathbb{E}%
[Z_{i}U_{i}]=0$ and $\mathbb{E}[Z_{i}V_{i}^{\prime }]=0$. The coefficient
matrix $\Pi _{0}\in \mathbb{R}^{r\times d}$ governs the relevance of the
instruments for $D_{i}$. To simplify the exposition, we omit included
exogenous regressors, which can be accommodated by standard
Frisch--Waugh--Lovell partialling-out arguments. The exclusion restriction
implies the moment condition $\mathbb{E}[g_{i}(\theta _{0})]=0$, where
\begin{equation*}
g_{i}(\theta )=Z_{i}(Y_{i}-D_{i}^{\prime }\theta ).
\end{equation*}%
The corresponding sample moments and uncentered second-moment matrix are
\begin{equation*}
\bar{g}(\theta )=\frac{1}{n}\sum_{i=1}^{n}Z_{i}(Y_{i}-D_{i}^{\prime }\theta
),\qquad \widehat{\Omega }(\theta )=\frac{1}{n}\sum_{i=1}^{n}Z_{i}Z_{i}^{%
\prime }\left( Y_{i}-D_{i}^{\prime }\theta \right) ^{2}.
\end{equation*}

These expressions make clear that $\bar g(\theta)$ is linear in $\theta$,
whereas $\widehat\Omega(\theta)$ is quadratic in $\theta$. Using the
adjugate formula for $\widehat\Omega(\theta)^{-1}$, the CUE criterion $%
\widehat Q(\theta)$ can therefore be written as a ratio of two polynomials in $\theta$%
, each of total degree at most $2r$. Despite the linearity of the underlying
moment function, the resulting criterion is a rational function of
potentially high degree.
Proposition~S.1 implies that this
function cannot be convex on $\mathbb R^d$ unless it is constant.
\exampleqed
\end{example}

The moment functions in Example~\ref{ex:iv} are simple and widely used in
applied work, yet they suffice to illustrate how difficult it can be to
minimize the CUE criterion. Although nonconvexity by itself need not create
serious computational difficulties when the criterion has a unique local
minimum, the following numerical exercises show that multiple local minima
can arise even in this simple linear IV model.

\begin{figure}[!htb]
\centering
\begin{subfigure}[t]{0.49\textwidth}
        \centering
        \includegraphics[width=\linewidth,trim={0 10mm 0 0},clip]{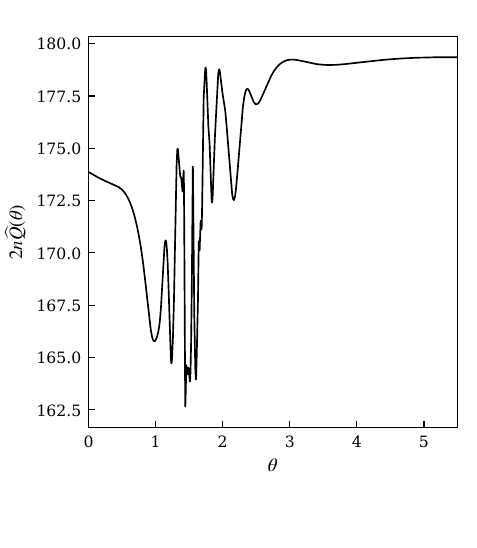}
        \caption{One endogenous regressor.\\
        \(n=200\), \(r=170\), \(\theta_0=1.5\).}
        \label{fig:iv-objective-scalar}
        \end{subfigure}\hfill
\begin{subfigure}[t]{0.49\textwidth}
        \centering
        \includegraphics[width=\linewidth,trim={0 10mm 0
0},clip]{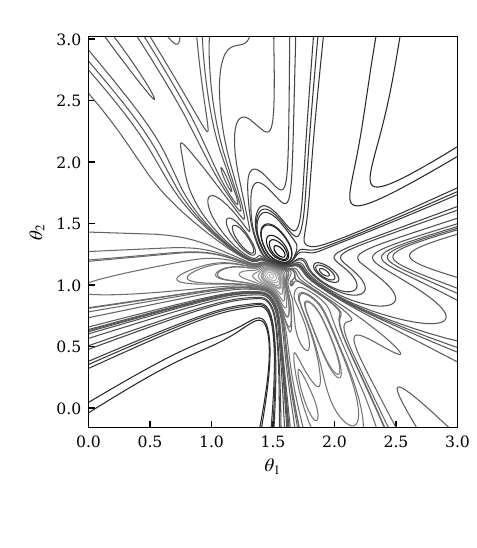}
        \caption{Two endogenous regressors.\\
        \(n=30\), \(r=10\), \(\theta_0=(1.5,1)'\).}
        \label{fig:iv-objective-bivariate}
        \end{subfigure}
\caption{CUE criterion functions in the linear IV model. Both panels display
$2n\widehat Q(\protect\theta)$, with homoskedastic errors and $\protect\kappa=4$. In
panel (a), the solid curve gives the scaled criterion value. In panel (b), darker
contours indicate higher criterion values.}
\label{fig:iv-objectives}
\end{figure}

\begin{continuedexample}{ex:iv}{Linear IV, cont.}
For $d\in\{1,2\}$, suppose the data are generated as follows. Independently
across observations, draw $Z_i\sim N(0,I_r)$, $U_i\sim N(0,1)$, and $e_i\sim
N(0,I_d)$, mutually independently, and set $V_{ij}=0.8U_i+0.6e_{ij}$ for $%
j=1,\ldots,d$. All entries in the first column of $\Pi_0$ equal $\kappa/%
\sqrt{r}$. When $d=2$, entries in its second column alternate between $%
\kappa/\sqrt{r}$ and $-\kappa/\sqrt{r}$, starting with the positive value.
Figure~\ref{fig:iv-objectives} illustrates the resulting CUE criterion with $%
\kappa=4$, implying strong joint instrument relevance in this design. Figure~%
\ref{fig:iv-objectives}(\subref{fig:iv-objective-scalar}) considers the
scalar case $d=1$, with many instruments relative to the sample size. With $%
n=200$, $r=170$, and $\theta_0=1.5$, the criterion exhibits repeated sharp
peaks and troughs. Figure~\ref{fig:iv-objectives}(%
\subref{fig:iv-objective-bivariate}) instead considers the case $d=2$ in a
small sample. With $n=30$, $r=10$, and $\theta_0=(1.5,1)^{\prime }$, the
criterion exhibits several local minima separated by narrow ridges.\exampleqed
\end{continuedexample}

Figure~\ref{fig:iv-objectives} shows that globally minimizing the CUE
criterion can be challenging even in simple linear IV models with
homoskedastic errors and strong identification. In both cases, the number
of instruments is large relative to the sample size, placing the exercise in a
many-instrument setting. Under weak
identification or heteroskedasticity, the behavior of the criterion can
become even more irregular. These computational challenges extend beyond
point estimation, since inference based on the CUE criterion may require
characterizing its level sets over the parameter space. This motivates
seeking an alternative representation of the CUE criterion that reveals
structure hidden in its original formulation and allows CUE-based
computations to be carried out without resorting to traditional numerical
optimization methods that may be unreliable in such irregular problems.

\subsection{A Generalized Empirical Likelihood Formulation}

\label{sec:adversarial}

An alternative representation of the continuously updating estimator,
particularly convenient for our purposes, is available from the generalized
empirical likelihood (GEL) literature. Although the connection between CUE
and GEL has been studied primarily for its statistical implications, as in
\citet{neweysmith2004}, we show that the algebraic structure of this
representation can also be exploited to develop computational methods for
CUE-based estimation and inference.

Following \citet{neweysmith2004}, let
the carrier function
$\rho\colon\mathcal{V}\rightarrow
\mathbb{R}$ be concave and twice continuously differentiable on an open
interval $\mathcal{V}$ containing zero. Normalize $\rho'(0)=\rho''(0)=-1$
and set $\rho(0)=0$ by subtracting a constant.
Define
\begin{equation}\label{eq:gel}
\widehat P(\theta,\lambda)
=\frac1n\sum_{i=1}^n\rho\bigl(\lambda^{\prime}g_i(\theta)\bigr),
\end{equation}
where $\lambda\in\Lambda(\theta)\mathrel{{\mathop{:}}\mkern-1.2mu{=}}
\{\lambda\in\mathbb{R}^r:\lambda^{\prime}g_i(\theta)\in\mathcal{V}
\text{ for all }i\}$. The generalized empirical likelihood estimator is
then defined as
\begin{equation*}
\widehat\theta_{\mathrm{GEL}}
\in\limfunc{argmin}_{\theta\in\Theta}
\sup_{\lambda\in\Lambda(\theta)}\widehat P(\theta,\lambda).
\end{equation*}

\begingroup
\setlength{\abovedisplayskip}{5pt plus 2pt minus 2pt}
\setlength{\belowdisplayskip}{5pt plus 2pt minus 2pt}
The GEL framework encompasses several well-known estimators as special
cases. In particular, empirical likelihood and exponential tilting are
obtained by setting $\rho(v)=\log(1-v)$ and $\rho(v)=1-e^v$, respectively.
Of particular interest for our purposes is the quadratic specification
$\rho(v)=-v-v^2/2$ on $\mathbb{R}$, which, as shown by
\citet[Theorem~2.1]{neweysmith2004}, yields the continuously updating
estimator. Indeed, under this specification, \eqref{eq:gel} becomes
\begin{equation} \label{eq:ns-profiled-gel}
\widehat P(\theta,\lambda)=-\lambda^{\prime}\bar g(\theta)
-\frac{1}{2}\lambda^{\prime}\widehat\Omega(\theta)\lambda.
\end{equation}
Positive definiteness of $\widehat\Omega(\theta)$ gives the unique
maximizing multiplier and the criterion \mbox{defined in \eqref{eq:obj}},
\begin{equation}\label{eq:cue-multiplier}
\lambda(\theta)=-\widehat\Omega(\theta)^{-1}\bar g(\theta), \qquad
\widehat Q(\theta)=-\frac{1}{2}\lambda(\theta)^{\prime }\bar g(\theta).
\end{equation}
Substituting the maximizing multiplier into \eqref{eq:ns-profiled-gel},
we therefore obtain
\begin{equation}
\sup_{\lambda\in\mathbb{R}^r}\widehat P(\theta,\lambda) =\widehat Q(\theta).
\label{eq:ns-quadratic-gel}
\end{equation}

The representation in \eqref{eq:ns-quadratic-gel} allows us to express
the continuously updating estimator as the solution to a minimax problem,
as the following proposition establishes.\par
\endgroup

\begin{proposition}[Quadratic GEL Representation of CUE]
\label{prop:cue-representations} Suppose $\widehat\Omega(\theta)$ is
symmetric positive definite for every $\theta\in\Theta$. If the minimum is
attained, the CUE satisfies
\begin{equation}
\widehat\theta\in \limfunc{argmin}_{\theta\in\Theta}\widehat{Q}(%
\theta) =\limfunc{argmin}_{\theta\in\Theta} \max_{\lambda\in\mathbb{R}%
^r}\widehat{P}(\theta,\lambda).  \label{eq:star}
\end{equation}
\end{proposition}

We note that, although the uncentered second-moment matrix
$\widehat\Omega(\theta)$ defined in \eqref{eq:hetS} arises naturally from
the GEL formulation in \eqref{eq:gel}, the quadratic representation in
\eqref{eq:ns-profiled-gel}--\eqref{eq:ns-quadratic-gel} and the resulting
minimax characterization in Proposition~\ref{prop:cue-representations}
remain valid for any symmetric positive-definite covariance estimator,
provided that $\widehat Q$ and $\widehat P$ are defined by
\eqref{eq:obj} and \eqref{eq:ns-profiled-gel}, respectively. Examples
include heteroskedasticity-robust, HAC, clustered, and multi-way clustered
estimators whenever they satisfy this condition. For a general covariance
estimator, however, the quadratic criterion in \eqref{eq:ns-profiled-gel}
need not admit the observation-level GEL representation in \eqref{eq:gel}.
Accordingly, in the general results of Section~\ref{sec:nep}, we allow
$\widehat\Omega(\theta)$ to denote any such covariance estimator that is
continuously differentiable in $\theta$.

\begingroup
\clubpenalty=10000
The computational appeal of the representation in
Proposition~\ref{prop:cue-representations} lies in the fact that, at the
cost of introducing an auxiliary variable $\lambda$, it allows us to work
directly with the sample moments and their covariance matrix, without
explicitly inverting the latter. More importantly, the quadratic dependence
of $\widehat P(\theta,\lambda)$ on $\lambda$ implies that the first-order
condition for the inner maximization is linear in $\lambda$. As we shall
see in the following section, this simple observation will play a central
role in our eigenvalue characterization of CUE.\par
\endgroup

\section{A Nonlinear Eigenvalue Approach}

\label{sec:nep}

Building on the quadratic GEL representation in
Proposition~\ref{prop:cue-representations}, we now show how the CUE
first-order conditions can be recast as a \textit{nonlinear eigenvalue
problem} that characterizes \textit{all} critical points of the CUE
criterion \textit{simultaneously}. To develop this characterization,
consider the minimax problem in \eqref{eq:star} and write
$\partial_j=\partial/\partial\theta_j$. If the moments and covariance
estimator are continuously differentiable, the joint first-order conditions
at an interior solution are
\begin{equation} \label{eq:FOCsystem}
\begin{aligned}
&\widehat\Omega(\theta)\lambda+\bar g(\theta)=0, \\[6pt]
&-[\partial_j\bar g(\theta)]^{\prime }\lambda
-\frac{1}{2}\lambda^{\prime }[\partial_j\widehat\Omega(\theta)]\lambda=0, \qquad
j=1,\ldots,d.
\end{aligned}
\end{equation}
The first equation determines the unique maximizing multiplier
$\lambda(\theta)$. By the envelope theorem, the remaining equations,
evaluated at this multiplier, are precisely the first-order conditions
for minimizing $\widehat Q(\theta)$.

Notice that the first equation in \eqref{eq:FOCsystem} is linear in
$\lambda$ for each fixed $\theta$. The remaining equations, however, are
generally quadratic in $\lambda$. An interesting feature of the quadratic
GEL representation is that, by introducing the derivatives of the
maximizing multiplier as additional auxiliary variables, we can obtain an
equivalent system of equations that is \textit{linear in all auxiliary
variables}. It is precisely this linearity that will allow us to recast
the CUE first-order conditions as a nonlinear eigenvalue problem.

\subsection{Estimation}

Recall from \eqref{eq:cue-multiplier} that the maximized value of the
quadratic GEL criterion is $\widehat Q(\theta)=-\lambda(\theta)'\bar g(\theta)/2$.
Rather than invoking the envelope theorem to dispense with the derivatives
of $\lambda(\theta)$, we now differentiate this expression directly.
The first-order conditions for minimizing $\widehat Q$ can therefore be written as
\begin{equation}  \label{eq:3}
\partial_j\widehat Q(\theta)=-\frac{1}{2}\left\{
\lambda(\theta)'\partial_j\bar g(\theta)
+\big[\partial_j\lambda(\theta)\big]'\bar g(\theta)\right\}=0,
\qquad j=1,\ldots,d.
\end{equation}

The maximizing multiplier $\lambda(\theta)=-\widehat\Omega(\theta)^{-1}
\bar g(\theta)$ appearing in \eqref{eq:3} satisfies
\begin{equation}  \label{eq:4}
\widehat\Omega(\theta)\lambda(\theta) + \bar g(\theta) = 0.
\end{equation}

Differentiating \eqref{eq:4} with respect to $\theta_j$ gives
\begin{equation}  \label{eq:5}
\left[\partial_j\widehat\Omega(\theta) \right]\lambda(\theta)+\widehat%
\Omega(\theta) \partial_j\lambda(\theta) + \partial_j\bar g(\theta) = 0,
\qquad j=1,\ldots,d.
\end{equation}

\begingroup
\clubpenalty=10000
Together, equations (\ref{eq:3}) to (\ref{eq:5}) characterize the solutions
to the first-order conditions of the minimax problem (\ref{eq:star}). The
first-order conditions for the outer minimization are enforced by (\ref{eq:3}%
), while equation (\ref{eq:4}) enforces the unique inner maximum, and (\ref%
{eq:5}) describes how that maximizing response varies with $\theta$. Local
minima, local maxima, and saddle points all satisfy these equations.\par
\endgroup

Importantly, in contrast to the original system in \eqref{eq:FOCsystem},
for each fixed $\theta$, the conditions described by equations (%
\ref{eq:3}) to (\ref{eq:5}) are linear in $\lambda(\theta)$, $%
\partial_j\lambda(\theta)$, and a constant coordinate. Collecting their
coefficients, we can therefore write these conditions as
\begin{equation}  \label{eq:6}
L_j(\theta)v_j =
\begin{pmatrix}
\widehat\Omega(\theta) & 0 & \bar g(\theta) \\
\partial_j\widehat\Omega(\theta) & \widehat\Omega(\theta) & \partial_j\bar
g(\theta) \\
\big[\partial_j\bar g(\theta) \big]^{\prime } & \bar g(\theta)^{\prime } & 0%
\end{pmatrix}
\begin{pmatrix}
\lambda(\theta) \\
\partial_j\lambda(\theta) \\
1%
\end{pmatrix}
=0, \qquad j=1,\ldots,d,
\end{equation}
where $L_j(\theta)$ denotes the $(2r+1)\times(2r+1)$ coefficient matrix and $%
v_j = (\lambda(\theta)^{\prime
},\partial_j\lambda(\theta)^{\prime },1)^{\prime }$.

This construction suggests that the solutions to the CUE first-order
conditions can be recovered by finding parameter vectors $\theta$ for which $%
L_j(\theta)v_j=0$ admits a nonzero solution $v_j$ for every $j=1,\ldots,d$.
This is precisely the structure of a \emph{nonlinear multiparameter
eigenvalue problem}, which we define below.

\begin{definition}[Nonlinear Multiparameter Eigenvalue Problem]
\label{def:nep} Let $\mathbb{F }\in \{\mathbb{R}, \mathbb{C}\}$, let $%
\Theta\subseteq\mathbb{F}^d$, and let $\mathsf{L}_j\colon\Theta\to\mathbb{F}%
^{n_j\times n_j}$, $j=1,\ldots,d$, be given matrix-valued functions. The
nonlinear multiparameter eigenvalue problem consists of finding $%
\theta\in\Theta$ and nonzero vectors $\mathsf{v}_j\in\mathbb{F}^{n_j}$ such
that
\begin{equation}
\mathsf{L}_j(\theta)\mathsf{v}_j=0,\qquad j=1,\ldots,d.  \label{eq:nep}
\end{equation}
\end{definition}

Such a $\theta$ is called an \emph{eigenvalue tuple}, and the corresponding $%
\mathsf{v}_j$ are associated \emph{eigenvectors}.

\begingroup
\looseness=-1\spaceskip=.30em plus .16em minus .15em\relax
We note that this definition encompasses several familiar special cases of
eigenvalue problems. When $\theta$ is a scalar parameter and
$\mathsf{L}(\theta)=M-\theta N$ for fixed square matrices $M$ and $N$,
equation~\eqref{eq:nep} becomes $M\mathsf{v}%
_1=\theta N\mathsf{v}_1$, a \emph{generalized} eigenvalue problem. Setting $%
N=I$ gives the usual \emph{standard} eigenvalue problem. When $\theta$ is a
vector parameter, affine dependence of each $\mathsf{L}_j(\theta)$ on $%
\theta $ gives a \emph{linear multiparameter} eigenvalue problem. Similarly,
\emph{quadratic} and \emph{polynomial multiparameter} eigenvalue problems
arise when the entries of these matrices are quadratic or polynomial
functions of the parameters. As we shall see, these cases will be
particularly important when we specialize our results to linear and
polynomial moment functions.\par
\endgroup

The following proposition establishes that the eigenvalue tuples solving the
nonlinear eigenvalue problem defined by (\ref{eq:6}) correspond precisely to
the solutions of the CUE first-order conditions, while the associated
eigenvectors recover $\lambda(\theta)$ and its derivatives $%
\partial_j\lambda(\theta)$.

\begin{proposition}[{\spaceskip=.32em minus .17em Nonlinear Eigenvalue Characterization of the CUE First-Order Conditions}]
\label{NEP} A parameter $\theta\in\Theta$ satisfies the CUE first-order
conditions $\partial_j\widehat Q(\theta)=0$ for every $j=1,\ldots,d$ if and only if $%
\theta$ is an eigenvalue tuple of the nonlinear multiparameter eigenvalue
problem
\begin{equation}  \label{eq:7}
L_j(\theta)v_j=0,\qquad j=1,\ldots,d,
\end{equation}
where $L_j(\theta)$ is the matrix defined in \eqref{eq:6}. Each associated
eigenvector $v_j$ can be uniquely normalized to have final coordinate equal
to one, in which case $v_j=\left(\lambda(\theta)^{\prime
},\partial_j\lambda(\theta)^{\prime },1\right)^{\prime }$.
\end{proposition}

Nonlinear eigenvalue problems have been extensively studied in numerical
linear algebra, motivated in part by applications in structural engineering,
acoustics, and control theory, and numerical methods have been developed for
both scalar-parameter and multiparameter formulations
\citep[see,
e.g.,][]{guetteltisseur2017,hochstenbachplestenjak2020}. Although solving
such problems in full generality can remain computationally intensive,
especially when seeking all admissible eigenvalue tuples, particular forms
of $\bar g(\theta)$ and $\widehat\Omega(\theta)$ can give the eigenvalue
problem additional structure that can be exploited to develop substantially
more efficient algorithms, a topic that we take up in Sections~\ref%
{sec:linear} and~\ref{sec:poly}.\footnote{%
Our characterization also applies to nonpolynomial moment functions.
Recent contributions developing numerical methods for scalar-parameter
nonlinear eigenvalue problems include %
\citet{guettelkressnervandereycken2024,tangsaad2024,liuromanshao2025,brunosantanatrefethen2026,liuromanshao2026,kressneretal2026,shaonakatsukasa2026}%
. For nonlinear multiparameter problems, numerical methods are developed
by \citet{plestenjak2016,hochstenbachplestenjak2020,graftownsend2026}, while %
\citet{dong2022,graftownsend2025,yinetal2026} focus specifically on the
polynomial case.} For now, we return to the general
multivariate specification of our running linear IV example to illustrate
the form of the matrices $L_j$ in a concrete setting.

\begin{continuedexample}{ex:iv}{Linear IV, cont.}
Returning to the covariance specification in \eqref{eq:hetS}, let $D_{ij}$ denote the $j$th component of $D_i$. Since $\partial_j\bar
g(\theta)=-n^{-1}\sum_i Z_iD_{ij}$ and $\partial_j\widehat\Omega(%
\theta)=-2n^{-1}\sum_i Z_iZ_i^{\prime }D_{ij}(Y_i-D_i^{\prime }\theta)$,
substitution into (\ref{eq:6}) gives the nonlinear
multiparameter eigenvalue problem $L_j(\theta)v_j=0$, $j=1,\ldots,d$, where
\begin{equation}  \label{eq:14}
L_j(\theta)= \frac1n\sum_{i=1}^n
\begin{pmatrix}
Z_iZ_i'(Y_i-D_i'\theta)^2 & 0 & Z_i(Y_i-D_i'\theta) \\
-2Z_iZ_i'D_{ij}(Y_i-D_i'\theta) & Z_iZ_i'(Y_i-D_i'\theta)^2 & -Z_iD_{ij} \\
-D_{ij}Z_i^{\prime } & (Y_i-D_i^{\prime }\theta)Z_i^{\prime } & 0%
\end{pmatrix}%
,
\end{equation}
and the associated eigenvectors can be uniquely normalized as $%
v_j=(\lambda(\theta)^{\prime },\partial_j\lambda(\theta)^{\prime
},1)^{\prime }$. Here, $\lambda(\theta)$ gives the maximizing GEL multiplier
associated with the instrument-residual products $Z_i(Y_i-D_i^{\prime }\theta)$,
and $\partial_j\lambda(\theta)$ describes how that multiplier changes with
the $j$th candidate structural \mbox{coefficient}.\exampleqed
\end{continuedexample}

\begingroup
\clubpenalty=10000
As a consequence of Proposition~\ref{NEP}, solving the nonlinear eigenvalue
problem (\ref{eq:7}) allows us not only to simultaneously recover all
candidate minimizers of $\widehat Q$ through the eigenvalue tuples $\theta$, but also
to evaluate their corresponding criterion values $%
-\lambda(\theta)'\bar g(\theta)/2$ using the values $\lambda(\theta)$
recovered from their associated normalized eigenvectors. When the CUE
minimum is attained on an open parameter space, the estimator can therefore be obtained by comparing
these enumerated values and selecting the eigenvalue tuple $\widehat{\theta}$
yielding the smallest criterion value, as the following theorem establishes.\par
\endgroup

\begin{theorem}[Eigenvalue Characterization of CUE]
\label{thm:cue} Suppose $\Theta$ is open and $\widehat Q$ attains its minimum on $\Theta$. Let
\begin{equation*}
\mathcal{E } = \left\{ \theta\in\Theta: L_j(\theta)v_j=0\text{
for some }v_j\ne0, \quad\text{for every }j=1,\ldots,d \right\}
\end{equation*}
denote the set of eigenvalue tuples of \eqref{eq:7}. Then $\mathcal{E}$ is
nonempty and
\begin{equation}  \label{eq:9}
\widehat{\theta}\in\limfunc{argmin}_{\theta\in\Theta}\widehat Q(\theta)
=\limfunc{argmin}_{\theta\in\mathcal E}
\left\{-\frac{1}{2}\lambda(\theta)'\bar g(\theta)\right\},
\end{equation}
where $\lambda(\theta)$ is the common first block of the eigenvectors $%
v_j=(\lambda(\theta)^{\prime }, \partial_j\lambda(\theta)^{\prime },
1)^{\prime }$. Thus, the CUE is an eigenvalue tuple whose associated
normalized eigenvectors yield the smallest criterion value $%
-\lambda(\theta)'\bar g(\theta)/2$.
\end{theorem}

Importantly, neither the construction of (\ref{eq:7}) nor the evaluation of $%
-\lambda(\theta)'\bar g(\theta)/2$ requires inversion or
factorization of $\widehat{\Omega }(\theta )$. This is particularly
advantageous in large-scale problems, where explicitly inverting this matrix
can be analytically cumbersome and numerically unstable in regions of the
parameter space where $\widehat{\Omega }(\theta )$ is nearly singular. The
eigenvalue characterization of CUE in Theorem~\ref{thm:cue} therefore
provides a natural basis for developing fast and reliable eigenvalue-based
methods for estimation that avoid explicit inversion of the covariance matrix.

\subsection{Inference and Confidence Sets}

A related construction can be used to characterize the level sets of $\widehat Q$.
Fix a prescribed level $c>0$. Since $2\widehat Q(\theta)=-\lambda(\theta)'\bar g(\theta)$, the equation $2\widehat Q(\theta)=c$ can be written as
\begin{equation*}
\lambda(\theta)^{\prime }\bar g(\theta)+c=0, \qquad \widehat\Omega(\theta)\lambda(\theta)+\bar g(\theta)=0.
\end{equation*}

These conditions involve the same auxiliary $\lambda(\theta)$ used for
estimation, but do not require its derivatives. Multiplying the second
equation by $c$ and substituting $c=-\lambda(\theta)'\bar g(\theta)$ in the second term, we obtain
the $r \times r $ homogeneous system
\begin{equation}  \label{eq:level-system}
\left[ c\widehat\Omega(\theta)-\bar g(\theta)\bar g(\theta)^{\prime }\right]%
\lambda(\theta)=0.
\end{equation}

The following proposition establishes that when $\theta$ is scalar, the
solutions to $2\widehat Q(\theta)=c$ are precisely the eigenvalues obtained from
solving the nonlinear eigenvalue problem defined by (\ref{eq:level-system}),
while the associated eigenvectors recover $\lambda(\theta)$.\footnote{%
It is interesting to note that the eigenvalue problem defined by
\eqref{eq:level-system} has order $r$, compared with $2r+1$ for the
first-order conditions. This has the somewhat surprising implication that,
within our approach, constructing an entire AR confidence set for a scalar
parameter can be computationally less demanding than obtaining a point
estimate. Indeed, as we shall see in Sections~\ref{sec:linear}
and~\ref{sec:poly}, under linear and polynomial moment restrictions the
nonlinear eigenvalue problems for estimation and AR inference can be reduced
to generalized eigenvalue problems, with those used for AR inference
involving smaller matrices than those used for point estimation.}

\begin{proposition}[Eigenvalue Characterization of Criterion Levels]
\label{prop:level} Fix $c>0$. A parameter $\theta\in\Theta \subseteq \mathbb{%
R}$ satisfies $2\widehat Q(\theta)=c$ if and only if $\theta$ is an eigenvalue of the
scalar nonlinear eigenvalue problem
\begin{equation}  \label{eq:level-matrix}
\left[ c\widehat\Omega(\theta)-\bar g(\theta)\bar g(\theta)^{\prime }\right]%
z=0, \qquad z\in\mathbb{R}^r\setminus\{0\}.
\end{equation}

Each associated eigenvector $z$ can be uniquely normalized to satisfy $%
z^{\prime }\bar g(\theta)=-c$, in which case $z=\lambda(\theta)$.
\end{proposition}

To connect Proposition~\ref{prop:level} with
inference, notice that every boundary point in $\Theta$ of the sublevel set $%
\mathcal{C}(c)=\{\theta\in\Theta:2\widehat Q(\theta)\leq c\}$ is a level crossing and
hence an eigenvalue of (\ref{eq:level-matrix}). When there are finitely many
such eigenvalues, continuity implies that $2\widehat Q(\theta)-c$ has a
constant sign between
successive eigenvalues and the endpoints of $\Theta$.
The entire set can therefore be recovered by enumerating the eigenvalues
and evaluating $2\widehat Q$ once within each interval.

\paragraph{Anderson--Rubin Confidence Sets.} Applying this
construction to the $S$ statistic $2n\widehat Q(\theta)$ of
\citet{stockwright2000}, which we refer to hereafter as the AR statistic,
allows us to compute weak-identification-robust confidence sets, as the
following theorem establishes.

\begin{theorem}[Eigenvalue-Based AR Confidence Sets]
\label{thm:confidence} Suppose $\Theta=(a,b)$, with $-\infty\leq
a<b\leq+\infty$, and $r$ is fixed. Assume that, at the true parameter $%
\theta_0\in\Theta$, $\sqrt n\,\bar g(\theta_0)\xrightarrow{d}N(0,\Omega_0)$
and $\widehat\Omega(\theta_0)\xrightarrow{p}\Omega_0$, where $\Omega_0$ is
positive definite. Let $t_1<\cdots<t_\ell$ be all the distinct eigenvalues
in $\Theta$ of the nonlinear eigenvalue problem in Proposition~\ref%
{prop:level} at level $q_{r,1-\alpha}/n$, assumed finite in number, with $%
\ell=0$ when there are none. Set $t_0=a$ and $t_{\ell+1}=b$, and choose any $%
s_k\in(t_k,t_{k+1})$, for $k=0,\ldots,\ell$. Then the confidence set based
on $2n\widehat Q(\theta)$, with limiting coverage $1-\alpha$, can be constructed as
\begin{equation}  \label{eq:ar-set}
\begin{aligned} \mathcal C^{\mathrm{AR}}_{1-\alpha} &=\{\theta\in\Theta:2n\widehat Q(\theta)\leq
q_{r,1-\alpha}\} =\{t_1,\ldots,t_\ell\} \;\cup\! \bigcup_{\substack{0\leq
k\leq\ell\\2n\widehat Q(s_k)<q_{r,1-\alpha}}} (t_k,t_{k+1}), \end{aligned}
\end{equation}
where $q_{r,1-\alpha}$ denotes the $1-\alpha$ quantile of the $\chi_r^2$
distribution, for $\alpha\in(0,1)$.
\end{theorem}

We note that in linear IV models the confidence sets in Theorem~\ref%
{thm:confidence} provide a hetero\-skedas\-ticity-robust generalization of
Anderson--Rubin inversion \citep{AR49}, and that, more generally, the
coverage result does not require a full-rank population Jacobian, so that
they remain valid under weak identification whenever the stated central
limit theorem and covariance consistency assumptions continue to hold.

The expression in (\ref{eq:ar-set}) has a straightforward computational
interpretation, as the eigenvalues mark the points at which the AR statistic
equals the cutoff, while the evaluations at $s_k$ determine which intervals
between successive endpoints should be included in the confidence set. Retaining these intervals together with the eigenvalues themselves recovers
the entire set, including any isolated points or
unbounded intervals. If there are no eigenvalues in $\Theta$, the procedure
simply evaluates the AR statistic once in $\Theta$, returning the entire
parameter space if the value is below the cutoff and the empty set if it is
above.

Turning to the case of a vector parameter $\theta $, we note that the level
sets of $2\widehat Q$ are still characterized by (\ref{eq:level-matrix}). In this
case, however, the corresponding problem does not have the multiparameter
eigenvalue form of Definition~\ref{def:nep}, and its solutions generally
form curves or higher-dimensional surfaces rather than isolated parameter
tuples. The full level set therefore cannot generally be recovered as a
finite list by eigensolvers designed to enumerate isolated eigenvalue
tuples. Nevertheless, holding all but one parameter fixed lets us
apply the scalar construction along slices of the parameter space and
interpolate between them to approximate the confidence set, an approach
that we illustrate for the bivariate linear IV example in Section~S-2 of the online supplement.

\begingroup
\setlength{\abovedisplayskip}{5pt plus 2pt minus 2pt}
\setlength{\belowdisplayskip}{5pt plus 2pt minus 2pt}
\setlength{\belowdisplayshortskip}{3pt plus 2pt minus 2pt}
\paragraph{Lagrange Multiplier Confidence Sets.} The same approach yields confidence sets based on the
weak-identification-robust Lagrange multiplier statistic. For a scalar
parameter $\theta$, the LM statistic is defined as
\begin{equation}
\func{LM}(\theta )=n\frac{\{\widehat{\mu }(\theta )^{\prime }\widehat{\Omega
}(\theta )^{-1}\bar{g}(\theta )\}^{2}}{\widehat{\mu }(\theta )^{\prime }%
\widehat{\Omega }(\theta )^{-1}\widehat{\mu }(\theta )},
\label{eq:lm-statistic}
\end{equation}%
where $\widehat\mu(\theta)$ is the \textit{adjusted derivative} given by
\begin{equation*}
\widehat\mu(\theta)=-\partial_\theta\bar g(\theta)
+\widehat\Gamma(\theta)\widehat\Omega(\theta)^{-1}\bar g(\theta),
\end{equation*}
and $\widehat\Gamma(\theta)$ denotes the $r\times r$ estimated cross-covariance matrix
\begin{equation*}
\widehat\Gamma(\theta)=\widehat{\func{Cov}}\!\left(
\sqrt n\,\partial_\theta\bar g(\theta),\sqrt n\,\bar g(\theta)\right).
\end{equation*}
Thus, $\widehat\mu(\theta)$ is obtained by removing from
$-\partial_\theta\bar g(\theta)$ its estimated linear projection on
$\bar g(\theta)$. In linear IV with a fixed joint reduced-form covariance
estimate, it equals the restricted first-stage mean of \citet{moreiramoreira2019}, up to
scale. For general moments, it gives the adjusted derivative used by %
\citet{klein}.\par
\endgroup

Notice that the inverse of $\widehat\Omega(\theta)$ enters
\eqref{eq:lm-statistic} both directly and through the adjusted derivative
$\widehat\mu(\theta)$. As in the case of point estimation, however, by
introducing auxiliary variables we can avoid explicit inversion of this
matrix and express the level crossings of the LM statistic as the
eigenvalues of a nonlinear eigenvalue problem, as the following proposition
establishes.

\begin{proposition}[Nonlinear Eigenvalue Characterization of LM Levels]
\label{prop:lm-level} Let $\Theta\subseteq\mathbb{R}$, and suppose that $%
\widehat\Omega(\theta)$ is symmetric positive definite and $%
\widehat\mu(\theta)\ne0$ for every $\theta\in\Theta$. For a fixed cutoff $%
c>0$, define the matrix of order $4r+2$
\begin{equation}
\mathcal{L}_c^{\mathrm{LM}}(\theta)=
\begin{pmatrix}
\widehat\Omega & 0 & -\widehat\Gamma & 0 & \partial_\theta\bar g & 0 \\
0 & \widehat\Omega & 0 & 0 & 0 & -\bar g \\
0 & 0 & \widehat\Omega & 0 & -\bar g & 0 \\
-\widehat\Gamma^{\prime } & \widehat\Gamma^{\prime } & 0 & \widehat\Omega & 0
& 0 \\
-(\partial_\theta\bar g)^{\prime } & (\partial_\theta\bar g)^{\prime } & 0 &
\bar g^{\prime } & 0 & 0 \\
n\bar g^{\prime } & 0 & 0 & 0 & 0 & -c%
\end{pmatrix},\label{eq:lm-level-matrix}
\end{equation}
where the arguments $\theta$ are suppressed. Then $\func{LM}(\theta)=c$
if and only if $\theta$ is an eigenvalue of the scalar nonlinear
eigenvalue problem
\begin{equation}
\mathcal{L}_c^{\mathrm{LM}}(\theta)v=0,\qquad
v=(v_1',v_2',v_3',v_4',v_5,v_6)'\ne0,
\label{eq:lm-lifted-nep}
\end{equation}
where $v_1,\ldots,v_4\in\mathbb{R}^r$ and $v_5,v_6\in\mathbb{R}$.
Each associated eigenvector can be uniquely normalized so that its last
coordinate equals one.
\end{proposition}

Importantly, the coefficient matrix in \eqref{eq:lm-level-matrix} involves only
$\bar g$, its derivative, $\widehat\Omega$, and $\widehat\Gamma$. Its
construction therefore requires neither computing the adjusted derivative
$\widehat\mu$ nor explicitly inverting the covariance matrix $\widehat\Omega$.
As in the case of AR inference, the resulting eigenvalue characterization
allows us to construct confidence sets by inverting the LM statistic, as
the following corollary establishes.

\begingroup
\setlength{\abovedisplayskip}{4pt plus 2pt minus 2pt}
\setlength{\belowdisplayskip}{4pt plus 2pt minus 2pt}
\setlength{\belowdisplayshortskip}{3pt plus 2pt minus 2pt}
\begin{corollary}[LM Confidence Sets]
\label{cor:lm-confidence} Suppose $\Theta=(a,b)$, allowing infinite
endpoints, and $\bar g$, $\widehat\Omega$, and $\widehat\mu$ are continuous,
with $\widehat\Omega$ positive definite and $\widehat\mu\ne0$ throughout $%
\Theta$. Let $t_1<\cdots<t_\ell$ be all the distinct eigenvalues in $\Theta$
of \eqref{eq:lm-lifted-nep} at $c=q_{1,1-\alpha}$, assumed finite in number.
Set $t_0=a$, $t_{\ell+1}=b$, and choose $s_k\in(t_k,t_{k+1})$. Then
\begin{equation}
\mathcal C^{\mathrm{LM}}_{1-\alpha}
=\{\theta\in\Theta:\func{LM}(\theta)\leq q_{1,1-\alpha}\}
=\{t_1,\ldots,t_\ell\}\cup
\bigcup_{\substack{0\leq k\leq\ell\\\func{LM}(s_k)<q_{1,1-\alpha}}}
(t_k,t_{k+1}),
\label{eq:lm-confidence-set}
\end{equation}
where $q_{1,1-\alpha}$ is the $1-\alpha$ quantile of $\chi_1^2$. If $\func{LM%
}(\theta_0)\xrightarrow{d}\chi_1^2$, this set has limiting coverage $%
1-\alpha $.
\end{corollary}
\endgroup

\begingroup
\clubpenalty=10000
As with AR, the eigenvalues identify the level crossings, and one
evaluation between successive crossings determines each accepted interval.
This recovers disconnected or unbounded confidence sets without first
computing a CUE estimate. If there are no crossings, a single evaluation
gives either the whole parameter space or the empty set. If LM is
identically equal to the cutoff, the whole parameter space is accepted.\par
\endgroup

To compare the LM and AR confidence sets, notice that, by the
Cauchy--Schwarz inequality, $0\leq\func{LM}(\theta)\leq 2n\widehat Q(\theta)$.
Although the LM statistic is therefore bounded above by the AR statistic,
the critical value for the LM test is also smaller whenever $r>1$,
corresponding to a $\chi_1^2$ rather than a $\chi_r^2$ distribution.
Consequently, the corresponding confidence sets need not be nested.
To see, in particular, why the LM test may fail to reject even at parameter
values for which the AR statistic is large, suppose that
$\widehat\Omega(\theta)$ is given by \eqref{eq:hetS} and $\widehat\Gamma(\theta)$
by the corresponding uncentered cross-moment estimator
\begin{equation}\label{eq:lm-uncentered}
\widehat\Gamma(\theta)=\frac1n\sum_{i=1}^n
[\partial_\theta g_i(\theta)]g_i(\theta)'.
\end{equation}
Under this specification,
\begin{equation*}
\partial_\theta\widehat\Omega(\theta)
=\widehat\Gamma(\theta)+\widehat\Gamma(\theta)',
\end{equation*}
so that differentiating the CUE criterion in \eqref{eq:obj} gives
\begin{equation}\label{eq:lm-cue-derivative}
\partial_\theta\widehat Q(\theta)
=-\widehat\mu(\theta)'\widehat\Omega(\theta)^{-1}\bar g(\theta).
\end{equation}
Consequently, the LM statistic in \eqref{eq:lm-statistic} can be written as
\begin{equation}\label{eq:lm-cue}
\operatorname{LM}(\theta)=n\frac{\{\partial_\theta\widehat Q(\theta)\}^2}
{\widehat\mu(\theta)'\widehat\Omega(\theta)^{-1}\widehat\mu(\theta)}.
\end{equation}
Thus, whereas the AR statistic is determined by the \textit{level} of the
CUE criterion, the LM statistic is determined by its suitably normalized
\textit{derivative}. In particular, the LM statistic vanishes at every
critical point of the CUE criterion at which it is well defined. The LM
confidence set therefore includes both local minima and local maxima,
even those at which the AR test rejects. As we shall illustrate in our
running examples, this feature can give rise to highly fragmented confidence
sets when the CUE criterion exhibits several local extrema.

\newpage
\section{Linear Moment Restrictions}

\label{sec:linear}

The preceding results provide eigenvalue characterizations of CUE estimation
and scalar confidence sets without imposing a particular functional form on
the moment restrictions. We now show how additional structure in these
restrictions allows the resulting nonlinear eigenvalue problems to be
exactly linearized, providing more direct computational procedures for both
estimation and inference. We begin with linear moment restrictions and
consider polynomial moments later. Throughout this section and the next,
we adopt the covariance specification in \eqref{eq:hetS} and, for LM
inference, the corresponding cross-moment estimator in \eqref{eq:lm-uncentered}.

Linear moment restrictions underlie many standard applications of the
generalized method of moments, including the linear instrumental variables
model we have been considering as our running example. Their practical
importance and simple algebraic structure make them a natural starting
point for exploring the computational advantages of our eigenvalue
approach. We therefore consider moment functions of the general linear form
\begin{equation}  \label{eq:10}
g_i(\theta)=a_i-B_i\theta =a_i-\sum_{k=1}^d b_{ik}\theta_k, \qquad
i=1,\ldots,n,
\end{equation}
where $a_i\in\mathbb{R}^r$ and $B_i\in\mathbb{R}^{r\times d}$ are known
functions of the observed data $w_i$ that do not depend on $\theta$, and $%
b_{ik}$ denotes the $k$th column of $B_i$. Under this specification, the
sample mean and second-moment matrix take the forms
\begin{equation*}
\begin{aligned} \bar g(\theta) &=\bar a-\sum_{k=1}^d\bar b_k\theta_k, \quad
\text{ and } \quad \widehat\Omega(\theta) =A-\sum_{k=1}^d C_k\theta_k
+\sum_{k=1}^d\sum_{\ell=1}^d H_{k\ell}\theta_k\theta_\ell, \end{aligned}
\end{equation*}
where the $r \times 1$ coefficients of $\bar{g}$ are the sample averages
\begin{equation*}
\bar a=\frac1n\sum_{i=1}^n a_i, \quad \text{ and } \quad \bar
b_k=\frac1n\sum_{i=1}^n b_{ik},
\end{equation*}
and the $r \times r$ coefficients of $\widehat{\Omega}$ are given by the
expressions
\begin{equation*}
A=\frac1n\sum_{i=1}^n a_i a_i', \quad
C_k=\frac1n\sum_{i=1}^n \left(a_i b_{ik}'+b_{ik}a_i'\right), \quad \text{and} \quad
H_{k\ell}=\frac1n\sum_{i=1}^n b_{ik}b_{i\ell}', \quad
k,\ell=1,\ldots,d.
\end{equation*}

Substituting these expressions into (\ref{eq:6}), we obtain a quadratic
matrix polynomial for each $L_j(\theta)$. \nopagebreak[4]Writing $m=2r+1$, the
corresponding $m\times m$ coefficient matrices for \mbox{$j,k,\ell=1,\ldots,d$}~are
\begin{equation}  \label{eq:linear-coefficients}
\setlength{\arraycolsep}{3.5pt}
L_j^{(0)}=
\begin{pmatrix}
A & 0 & \bar a \\
-C_j & A & -\bar b_j \\
-\bar b_j^{\prime } & \bar a^{\prime } & 0%
\end{pmatrix}%
, \quad L_j^{(k)}=
\begin{pmatrix}
-C_k & 0 & -\bar b_k \\
H_{jk}+H_{kj} & -C_k & 0 \\
0 & -\bar b_k^{\prime } & 0%
\end{pmatrix}%
, \quad R^{(k\ell)}=
\begin{pmatrix}
H_{k\ell} & 0 & 0 \\
0 & H_{k\ell} & 0 \\
0 & 0 & 0%
\end{pmatrix}%
.
\end{equation}

Given these coefficients, Proposition~\ref{NEP} yields the following
quadratic eigenvalue characterization of the CUE first-order conditions.

\begin{corollary}[Quadratic Eigenvalue Characterization of Linear CUE]
\label{QEP} Under the linear moment specification \eqref{eq:10}, a parameter
$\theta\in\Theta$ satisfies the CUE first-order conditions $%
\partial_j\widehat Q(\theta)=0$ for every $j=1,\ldots,d$ if and only if $\theta$ is
an eigenvalue tuple of the quadratic multiparameter eigenvalue problem
\begin{equation}  \label{eq:11}
\left[ L_j^{(0)} +\sum_{k=1}^d\theta_kL_j^{(k)} +\sum_{k=1}^d\sum_{\ell=1}^d
\theta_k\theta_\ell R^{(k\ell)} \right]v_j=0, \qquad j=1,\ldots,d,
\end{equation}
where $L_j^{(0)}$, $L_j^{(k)}$, and $R^{(k\ell)}$ are the coefficient
matrices defined in \eqref{eq:linear-coefficients}. Each associated
eigenvector $v_j$ can be uniquely normalized to have final coordinate equal
to one, in which case $v_j=(\lambda(\theta)^{\prime
},\partial_j\lambda(\theta)^{\prime },1)^{\prime }$.
\end{corollary}

We illustrate Corollary 2 in the linear IV model with one endogenous regressor.

\begin{continuedexample}{ex:iv}{Linear IV, cont.}
For $d=1$, the moment functions $g_i(\theta)=Z_i(Y_i-D_i\theta)$ have
coefficients $a_i=Z_iY_i$ and $b_{i1}=Z_iD_i$ in (\ref{eq:10}). Expanding
the residuals in (\ref{eq:14}) and collecting powers of $\theta$, we obtain $%
L(\theta)=L_0+\theta L_1+\theta^2L_2$, where
\begin{equation*}
L_0=\frac1n\sum_{i=1}^n
\begin{pmatrix}
Y_i^2Z_iZ_i^{\prime } & 0 & Y_iZ_i \\
-2Y_iD_iZ_iZ_i^{\prime } & Y_i^2Z_iZ_i^{\prime } & -D_iZ_i \\
-D_iZ_i^{\prime } & Y_iZ_i^{\prime } & 0%
\end{pmatrix}%
,
\end{equation*}
\begin{equation*}
L_1=\frac1n\sum_{i=1}^n
\begin{pmatrix}
-2Y_iD_iZ_iZ_i^{\prime } & 0 & -D_iZ_i \\
2D_i^2Z_iZ_i^{\prime } & -2Y_iD_iZ_iZ_i^{\prime } & 0 \\
0 & -D_iZ_i^{\prime } & 0%
\end{pmatrix}%
, \qquad L_2=\frac1n\sum_{i=1}^n
\begin{pmatrix}
D_i^2Z_iZ_i^{\prime } & 0 & 0 \\
0 & D_i^2Z_iZ_i^{\prime } & 0 \\
0 & 0 & 0%
\end{pmatrix}%
.
\end{equation*}

By Corollary~\ref{QEP}, the solutions to the CUE first-order condition are
therefore precisely the eigenvalues in $\Theta$ of the quadratic eigenvalue
problem
\begin{equation}  \label{eq:15}
\left(L_0+\theta L_1+\theta^2L_2\right)v=0, \qquad v\neq0.
\end{equation}

Although the CUE criterion can exhibit the irregular behavior illustrated in
Figure~\ref{fig:iv-objectives}, its first-order conditions can therefore be
expressed through a quadratic eigenvalue problem whose coefficient matrices
are constructed directly from the data, without inverting or factorizing the
uncentered second-moment matrix $\widehat\Omega(\theta)$ in (\ref{eq:hetS}).\exampleqed
\end{continuedexample}

\begingroup
\interlinepenalty=10000
Quadratic eigenvalue problems have been extensively studied in numerical
linear algebra. The main computational advantage of this specialization is
that it allows us to replace the nonlinear eigenvalue problem with a
higher-dimensional \textit{linear} eigenvalue problem through an \textit{%
exact} algebraic linearization. Such linearizations are discussed by %
\citet{tisseurmeerbergen2001} for scalar-parameter quadratic problems and by %
\citet{mackeyetal2006} for more general matrix polynomials, with
corresponding constructions for quadratic two-parameter problems developed
by \citet{muhicplestenjak2010} and \citet{linearizations}. For the problem
in (\ref{eq:11}), the resulting linear representation preserves the finite
eigenvalue tuples and allows the corresponding eigenvectors to be recovered
without introducing any approximation, as the following proposition
establishes.\par
\endgroup

\begin{proposition}[Linear Multiparameter Eigenvalue Characterization of
Linear CUE]
\label{GEP} Under the linear moment specification \eqref{eq:10}, a parameter
$\theta\in\Theta$ satisfies the CUE first-order conditions $%
\partial_j\widehat Q(\theta)=0$ for every $j=1,\ldots,d$ if and only if $\theta$ is
an eigenvalue tuple of the linear multiparameter eigenvalue problem
\begin{equation}  \label{eq:12}
\left(M_j-\sum_{k=1}^d\theta_kN_k\right)u_j=0, \qquad j=1,\ldots,d,
\end{equation}
where, for $j,k=1,\ldots,d$, the coefficient matrices are
\begin{equation*}
M_j=
\begin{pmatrix}
L_j^{(0)} & L_j^{(1)} & \cdots & L_j^{(d)} \\
0 & I_m &  & 0 \\
\vdots &  & \ddots &  \\
0 & 0 &  & I_m%
\end{pmatrix}%
, \qquad N_k=
\begin{pmatrix}
0 & -R^{(k1)} & \cdots & -R^{(kd)} \\
0 & 0 & \cdots & 0 \\
\vdots & \vdots &  & \vdots \\
I_m & 0 & \cdots & 0 \\
\vdots & \vdots &  & \vdots \\
0 & 0 & \cdots & 0%
\end{pmatrix}%
,
\end{equation*}
with $I_m$ occupying the $k$th lower block row of $N_k$. Each associated
eigenvector $u_j\in\mathbb{C}^{m(d+1)}$ can be uniquely normalized so that
the last coordinate of its first $m$-dimensional block equals one, in which
case $u_j=(v_j^{\prime },\theta_1v_j^{\prime },\ldots,\theta_dv_j^{\prime
})^{\prime }$, with $v_j=(\lambda(\theta)^{\prime
},\partial_j\lambda(\theta)^{\prime },1)^{\prime }$.
\end{proposition}

\begingroup
\brokenpenalty=10000
\interlinepenalty=10000
Proposition~\ref{GEP} therefore allows us to implement the characterization
of CUE in Theorem~\ref{thm:cue} by solving a \textit{linear} multiparameter
eigenvalue problem. The finite real eigenvalue tuples of (\ref{eq:12}) in $%
\Theta$ identify all candidate minimizers of $\widehat Q$, while the first $r$
entries of their associated normalized eigenvectors recover $\lambda(\theta)$%
, allowing us to evaluate the corresponding criterion values $%
-\lambda(\theta)'\bar g(\theta)/2$ directly at each candidate.
Whenever these tuples can be enumerated and the CUE minimum is attained, the
estimator can thus be obtained by comparing these values and selecting the
eigenvalue tuples yielding the smallest criterion value, without requiring a
direct numerical search over the potentially irregular criterion function.

\endgroup
To illustrate this procedure, we return to the scalar case of our running
linear IV example, in which case (\ref{eq:12}) takes the familiar form of a
generalized eigenvalue problem.

\begin{continuedexample}{ex:iv}{Linear IV, cont.}
Using the coefficient matrices $L_0$, $L_1$, and $L_2$ obtained in the
quadratic representation (\ref{eq:15}), define
\begin{equation*}
M=
\begin{pmatrix}
L_0 & L_1 \\
0 & I_{2r+1}%
\end{pmatrix}%
, \qquad N=
\begin{pmatrix}
0 & -L_2 \\
I_{2r+1} & 0%
\end{pmatrix}%
.
\end{equation*}
By Proposition~\ref{GEP}, the quadratic eigenvalue problem (\ref{eq:15}) is
exactly equivalent to the generalized eigenvalue problem
\begin{equation}  \label{eq:16}
\left(M-\theta N\right)u=0, \qquad u\neq0,
\end{equation}
where $u=(v^{\prime },\theta v^{\prime })^{\prime }$. The finite real
generalized eigenvalues in $\Theta$ are therefore precisely the solutions to
the scalar CUE first-order condition. Normalize $u$ so that the last
coordinate of its first $(2r+1)$-dimensional block equals one. The first $r$
entries then recover $\lambda(\theta)$, allowing the criterion value $%
\widehat Q(\theta)=-\lambda(\theta)'\bar g(\theta)/2$ to be evaluated at each
candidate. Whenever the CUE minimum is attained, selecting the eigenvalues
yielding the smallest of these values gives the continuously updating
estimator, as established by Theorem~\ref{thm:cue}.\exampleqed
\end{continuedexample}

\begin{figure}[!htb]
\centering
\begin{subfigure}[t]{0.49\textwidth}
        \centering
        \includegraphics[width=\linewidth]{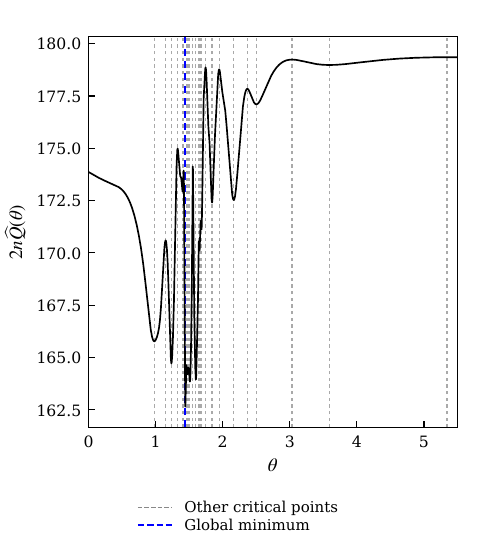}
        \caption{One endogenous regressor.\\
        \(n=200\), \(r=170\), \(\theta_0=1.5\).}
        \label{fig:iv-objective-scalar-solutions-scalar}
        \end{subfigure}\hfill
\begin{subfigure}[t]{0.49\textwidth}
        \centering
\includegraphics[width=\linewidth]{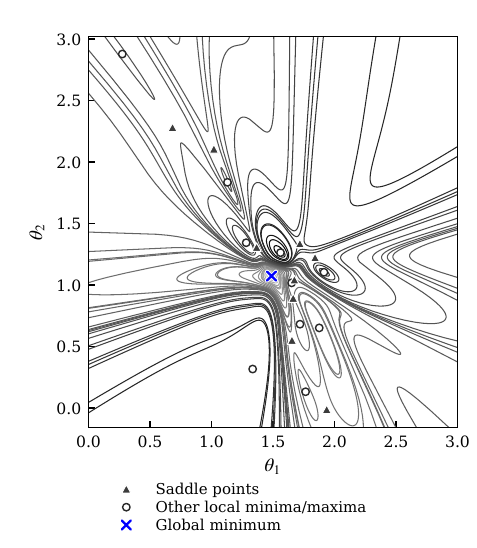}
        \caption{Two endogenous regressors.\\
        \(n=30\), \(r=10\), \(\theta_0=(1.5,1)'\).}
        \label{fig:iv-objective-scalar-solutions-bivariate}
        \end{subfigure}
\caption{Critical points of the CUE criterion functions in the linear IV
model, recovered using the linearized eigenvalue construction of Proposition~%
\protect\ref{GEP}. Both panels display $2n\widehat Q(\protect\theta)$ under
homoskedasticity with $\protect\kappa=4$. In panel (a), the solid curve
traces the scalar criterion function, whose critical points are computed by
applying the QZ algorithm to (\protect\ref{eq:16}). In panel (b), darker
contours indicate higher criterion values, and the critical points are
computed using the \texttt{twopareig} routine in \texttt{MultiParEig} for
the corresponding linear two-parameter eigenvalue problem.}
\label{fig:iv-objectives-sols}
\end{figure}

In the scalar case, the generalized eigenvalue problem (\ref{eq:16}) allows
us to implement the estimation procedure using standard routines based on
the QZ algorithm of \citet{QZ}, which supply both the eigenvalues and the
associated eigenvectors needed for the criterion comparison in Theorem~\ref%
{thm:cue}. For several parameters, the linearized problem (\ref{eq:12})
instead requires specialized multiparameter eigensolvers, for which
implementations are available in the \texttt{MultiParEig} toolbox of %
\citet{multipareig}. Figure~\ref{fig:iv-objectives-sols} illustrates
this computational approach in our running linear IV example, applying
Theorem~\ref{thm:cue} through the linearized construction of Proposition~\ref%
{GEP} to the same two samples as in Figure~\ref%
{fig:iv-objectives}. In both cases, the complete set of critical points, and
hence the global minimum, was recovered with negligible computation time,
without requiring a direct numerical search over the irregular~criterion~function.

\newpage

The quadratic structure of linear moment restrictions also allows us to
implement the confidence-set constructions of Theorem~\ref{thm:confidence}
and Corollary~\ref{cor:lm-confidence} through generalized eigenvalue problems.
We begin with AR inference. Consider a scalar parameter and fix $c>0$.
Substituting the expressions for $\bar g(\theta)$ and
$\widehat\Omega(\theta)$ into \eqref{eq:level-matrix}, we find that the
level crossings $2\widehat Q(\theta)=c$ are precisely the eigenvalues in
$\Theta$ of the quadratic eigenvalue problem
\begin{equation}  \label{eq:linear-level}
\left[ cA-\bar a\bar a^{\prime }+\theta\left(-cC_1+\bar a\bar b_1^{\prime
}+\bar b_1\bar a^{\prime }\right) +\theta^2\left(cH_{11}-\bar b_1\bar
b_1^{\prime }\right) \right]z=0,
\end{equation}
where $z\in\mathbb{R}^r\setminus\{0\}$ and the sample quantities are defined
as before. Applying an exact linearization procedure similar to that used
for point estimation, we can therefore express these level crossings as
generalized eigenvalues, as the following proposition establishes.

\newpage
\begin{proposition}[Generalized Eigenvalue Characterization of Criterion
Levels]
\label{cor:confidence} Under the linear moment specification \eqref{eq:10},
fix $c>0$ and suppose that $2\widehat Q$ is not identically equal to $c$. A parameter $%
\theta\in\Theta\subseteq\mathbb{R}$ satisfies $2\widehat Q(\theta)=c$ if and only if $%
\theta$ is an eigenvalue of the generalized eigenvalue problem
\begin{equation}  \label{eq:level-pencil}
\left[
\begin{pmatrix}
cA-\bar a\bar a^{\prime } & -cC_1+\bar a\bar b_1^{\prime }+\bar b_1\bar
a^{\prime } \\
0 & I_r%
\end{pmatrix}
-\theta
\begin{pmatrix}
0 & -cH_{11}+\bar b_1\bar b_1^{\prime } \\
I_r & 0%
\end{pmatrix}
\right]w=0,
\end{equation}
where $w\in\mathbb{C}^{2r}\setminus\{0\}$. Each associated eigenvector has
the form $w=(z^{\prime },\theta z^{\prime })^{\prime }$ and can be uniquely
normalized by $z^{\prime }\bar g(\theta)=-c$, in which case $%
z=\lambda(\theta) $. There are at most $2r$ distinct eigenvalues in $\Theta$.
\end{proposition}

We now turn to LM inference. Under the linear moment specification
\eqref{eq:10}, the sample moment derivative and the cross-moment matrix
introduced in Section~\ref{sec:nep} take the particularly simple forms
\begin{equation}\label{eq:linear-lm-moments}
\partial_\theta\bar g(\theta)=-\bar b_1,\qquad
\widehat\Gamma(\theta)=-\frac1n\sum_{i=1}^n b_{i1}a_i'+\theta H_{11}.
\end{equation}
Substituting these expressions, together with those for $\bar g(\theta)$
and $\widehat\Omega(\theta)$, into \eqref{eq:lm-lifted-nep}, we obtain the
quadratic eigenvalue problem
\begin{equation}\label{eq:linear-lm-level}
\left(K_0^{\mathrm{LM}}+\theta K_1^{\mathrm{LM}}+\theta^2K_2^{\mathrm{LM}}\right)v=0,
\end{equation}
where $K_k^{\mathrm{LM}}$ denotes the coefficient of $\theta^k$ in the
matrix polynomial $\mathcal L_c^{\mathrm{LM}}(\theta)$, with
explicit expressions provided in Section~S-1 of the online
supplement. Each coefficient matrix has order $4r+2$. Applying the same
linearization procedure used for AR inference yields the following result.

\begin{corollary}[Generalized Eigenvalue Characterization of LM Levels]
\label{cor:linear-lm}
Under the linear moment specification \eqref{eq:10} and the covariance
specification introduced at the end of Section~\ref{sec:nep}, suppose that
the assumptions of Proposition~\ref{prop:lm-level} hold. Fix $c>0$ and
suppose that $\operatorname{LM}$ is not identically equal to $c$. A
parameter $\theta\in\Theta\subseteq\mathbb R$ satisfies
$\operatorname{LM}(\theta)=c$ if and only if $\theta$ is an eigenvalue of
the generalized eigenvalue problem
\begin{equation}\label{eq:linear-lm-gep}
\left[
\begin{pmatrix}
K_0^{\mathrm{LM}}&K_1^{\mathrm{LM}}\\
0&I_{4r+2}
\end{pmatrix}
-\theta
\begin{pmatrix}
0&-K_2^{\mathrm{LM}}\\
I_{4r+2}&0
\end{pmatrix}
\right]w=0,
\end{equation}
where $w\in\mathbb C^{8r+4}\setminus\{0\}$. Each associated eigenvector
has the form $w=(v',\theta v')'$ and can be uniquely normalized so that
$v_6=1$ in the notation of \eqref{eq:lm-lifted-nep}. There are at most
$8r-4$ distinct eigenvalues in $\Theta$.
\end{corollary}

Together with Theorem~\ref{thm:confidence} and
Corollary~\ref{cor:lm-confidence}, Proposition~\ref{cor:confidence} and
Corollary~\ref{cor:linear-lm} yield the following concrete procedure for
constructing AR and LM confidence sets on an interval parameter space
$\Theta=(a,b)$, whenever the corresponding statistic is not identically
equal to its cutoff.

\begin{enumerate}
\setlength{\itemsep}{2pt}
\setlength{\parsep}{0pt}
\item For AR inference, set $c=q_{r,1-\alpha}/n$ and form the two
coefficient matrices in \eqref{eq:level-pencil}. For LM inference, set
$c=q_{1,1-\alpha}$ and form the two coefficient matrices in
Corollary~\ref{cor:linear-lm}.

\item Solve the corresponding generalized eigenvalue problem using QZ and
retain its finite real eigenvalues in $\Theta$. Order the distinct retained
values as $t_1<\cdots<t_\ell$, with $\ell=0$ if there are none, and set
$t_0=a$ and $t_{\ell+1}=b$.

\item Choose any $s_k\in(t_k,t_{k+1})$ for each $k=0,\ldots,\ell$, and
evaluate the corresponding test statistic at $s_k$. Retain the intervals
for which the statistic is below its critical value and include every
eigenvalue $t_1,\ldots,t_\ell$, obtaining the confidence set in
\mbox{\eqref{eq:ar-set} or \eqref{eq:lm-confidence-set}, respectively.}
\end{enumerate}

If no eigenvalues are found in $\Theta$, the third step reduces to a single
evaluation of the statistic, returning the entire parameter space if the
value is below the cutoff and the empty set if it is above. In the
exceptional case in which the statistic is identically equal to its cutoff,
the confidence set is simply $\Theta$.

Importantly, the generalized eigenvalue problem used for AR inference has
order $2r$, compared with $2(2r+1)$ for scalar point estimation. Thus,
constructing an entire AR confidence set requires solving a smaller
eigenvalue problem than obtaining a single point estimate. The reverse is
true for LM inference, for which the corresponding generalized eigenvalue
problem has order $4(2r+1)$. In both cases, however, the level crossings can
be recovered directly, without first computing a CUE estimate. We return
to the scalar case of our running linear IV example to illustrate both
constructions.

\begin{continuedexample}{ex:iv}{Linear IV, cont.}
For moment functions $g_i(\theta)=Z_i(Y_i-D_i\theta)$ with scalar $\theta$, the
quadratic eigenvalue problem (\ref{eq:linear-level}) becomes
\begin{equation*}
\medmuskip=3mu
\Biggl[ \frac{c}{n}\sum_{i=1}^n Y_i^2Z_iZ_i' -\bar a\bar
a'+\theta\left( -\frac{2c}{n}\sum_{i=1}^n Y_iD_iZ_iZ_i' +\bar a\bar
b_1'+\bar b_1\bar a' \right)+\theta^2\left( \frac{c}{n}\sum_{i=1}^n
D_i^2Z_iZ_i' -\bar b_1\bar b_1' \right) \Biggr]z=0,
\end{equation*}
\newpage
\begingroup
\setlength{\abovedisplayskip}{7pt plus 2pt minus 2pt}
\setlength{\belowdisplayskip}{7pt plus 2pt minus 2pt}
\setlength{\belowdisplayshortskip}{4pt plus 2pt minus 2pt}
where $\bar a=n^{-1}\sum_i Z_iY_i$ and $\bar b_1=n^{-1}\sum_i Z_iD_i$. The
generalized eigenvalue problem (\ref{eq:level-pencil}) then takes the form
\begin{equation}  \label{eq:iv-level-gep}
\bigl(M_c^{\mathrm{AR}}-\theta N_c^{\mathrm{AR}}\bigr)w=0,
\end{equation}
where $w=(z^{\prime },\theta z^{\prime })^{\prime }\ne0$ and
\begin{equation*}
\begin{aligned} M_c^{\mathrm{AR}}&= \begin{pmatrix} \frac{c}{n}\sum_i Y_i^2Z_iZ_i'-\bar
a\bar a' & -\frac{2c}{n}\sum_i Y_iD_iZ_iZ_i' +\bar a\bar b_1'+\bar b_1\bar
a'\\ 0&I_r \end{pmatrix}, \\[1ex] N_c^{\mathrm{AR}}&= \begin{pmatrix} 0&-\frac{c}{n}\sum_i
D_i^2Z_iZ_i'+\bar b_1\bar b_1'\\ I_r&0 \end{pmatrix}. \end{aligned}
\end{equation*}
This problem has order $2r$. With $c=q_{r,1-\alpha}/n$, its finite real
eigenvalues in $\Theta$ supply the level crossings needed to construct the
confidence set in Theorem~\ref{thm:confidence}.
For LM inference, the cross-moment matrix takes the form
\begin{equation}\label{eq:iv-lm-gamma}
\widehat\Gamma(\theta)=-\frac1n\sum_{i=1}^n Z_iZ_i'D_i(Y_i-D_i\theta)
=-\frac{1}{2} C_1+\theta H_{11}.
\end{equation}
Thus, in this example, the coefficient matrices entering the generalized
eigenvalue problem of Corollary~\ref{cor:linear-lm} can be constructed
entirely from the same sample quantities used for estimation and AR
inference. The resulting problem has order $4(2r+1)$, and its finite real
eigenvalues in $\Theta$, obtained by setting $c=q_{1,1-\alpha}$, supply the
level crossings needed to construct the LM confidence set in
Corollary~\ref{cor:lm-confidence}.\exampleqed\par
\endgroup
\end{continuedexample}

\begin{figure}[!htbp]
\centering
\includegraphics[width=\textwidth]{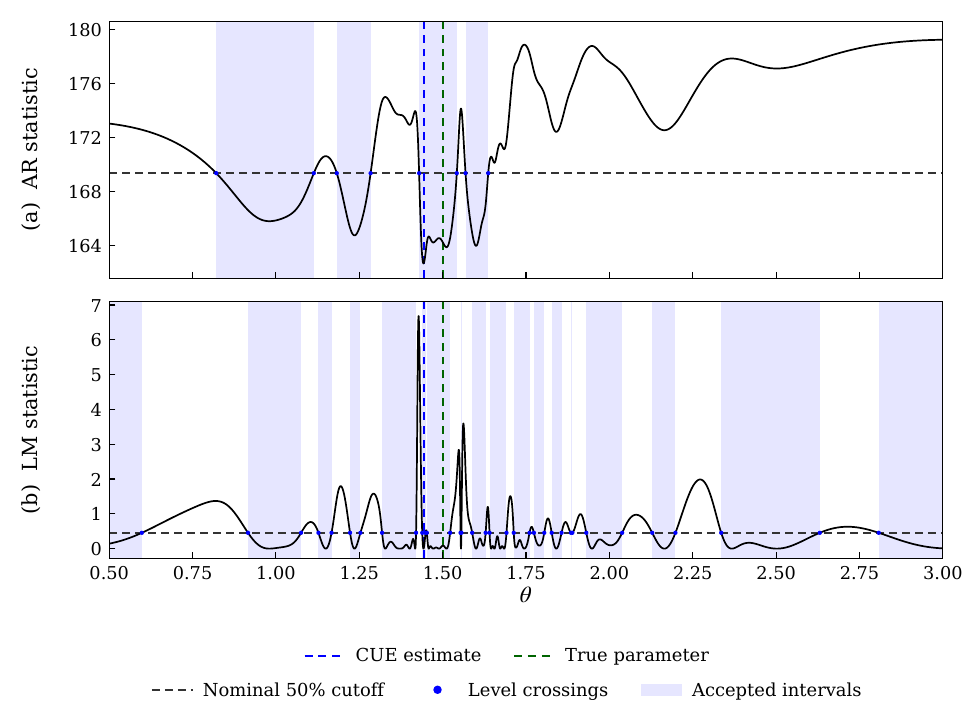}
\caption{Nominal 50\% confidence sets in the scalar linear IV model,
constructed using the generalized eigenvalue characterizations of
Proposition~\protect\ref{cor:confidence} and
Corollary~\protect\ref{cor:linear-lm}. Both panels use the same simulated
sample, with $n=200$, $r=170$, and $\kappa=4$. In each panel, the dashed
vertical lines mark the CUE estimate in blue and the true parameter
value $\theta_0=1.5$ in dark green. The
solid curves trace the AR statistic in panel (a) and the LM statistic in
panel (b). The dashed horizontal lines mark the respective cutoffs $q_{170,0.5}$
and $q_{1,0.5}$. Dots mark the level crossings computed using the QZ
algorithm, and the shaded regions identify the accepted intervals.
The displayed range $[0.5,\,3]$ contains all eight AR crossings and 34 of
the 36 LM crossings. The two outermost LM intervals extend beyond this
range but are bounded. They are approximately
$[-7.2148,\,0.5979]$ and $[2.8078,\,7.4034]$.}
\label{fig:iv-confidence}
\end{figure}

Figure~\ref{fig:iv-confidence} illustrates both confidence-set constructions
in our running linear IV example, using the same sample as
Figure~\ref{fig:iv-objectives}(\subref{fig:iv-objective-scalar}). At the
nominal 50\% level, the generalized eigenvalue problem
\eqref{eq:iv-level-gep}, of order 340, yields eight AR level crossings,
which, together with criterion evaluations between successive crossings,
determine the four disjoint intervals shaded in panel~(a). Applying
Theorem~\ref{thm:confidence} gives the confidence set
\begin{equation*}
\mathcal C^{\mathrm{AR}}_{0.5}\approx
[0.8210,\,1.1136]\cup[1.1825,\,1.2840]
\cup[1.4294,\,1.5425]\cup[1.5687,\,1.6367].
\end{equation*}
For LM inference, the corresponding generalized eigenvalue problem has
order 1,364 and yields 36 level crossings at the same nominal confidence
level, determining 18 disjoint intervals. As panel (b) illustrates, some
of these intervals are remarkably narrow. For instance, the component
$[1.5537,\,1.5562]$ would be missed entirely by evaluating the statistic on
a grid of multiples of $0.01$. Nevertheless, all 18 components are recovered
through a single generalized eigenvalue computation and the interval
evaluations described above.

\clearpage

\section{Polynomial Moment Restrictions}

\label{sec:poly}
\begingroup
\clubpenalty=10000
\widowpenalty=10000

The computational approach developed in Section~\ref{sec:linear} for linear
moment restrictions extends naturally to moment functions that are
polynomial in the parameter vector. Although higher-degree moments lead to
larger eigenvalue problems, their polynomial structure still allows exact
linearization, preserving the same approach to estimation and inference
considered in the preceding section. In this section, we therefore
generalize our previous results to moment functions of the form
\begin{equation}  \label{eq:17}
g_i(\theta) =\sum_{|\alpha|\leq J}c_{i,\alpha}\theta^\alpha, \qquad
i=1,\ldots,n,
\end{equation}
where $J\geq1$ is an integer and $c_{i,\alpha}\in\mathbb{R}^r$ are known
functions of the observed data $w_i$ that do not depend on $\theta$. Here, $%
\alpha\in\mathbb{Z}_{\geq0}^d$ is a multi-index, with $|\alpha|=\sum_{k=1}^d%
\alpha_k$ and $\theta^\alpha=\prod_{k=1}^d\theta_k^{\alpha_k}$.

Polynomial moment restrictions can arise even in models whose primitive
structural equations are linear, as the following dynamic panel example
illustrates.

\begin{example}[Dynamic Panel]
\label{ex:dynamic-panel} As a running example for this section, consider the
scalar autoregressive panel data model
\begin{equation*}
Y_{it}=\eta_i+\rho_0Y_{i,t-1}+\varepsilon_{it}, \qquad t=1,\ldots,T,\quad
i=1,\ldots,n,
\end{equation*}
where $T\geq3$, $\rho_0\in\Theta=(-1,1)$, and $\eta_i$ is an unobserved
individual effect. Suppose the vectors $(\eta_i,Y_{i0},\varepsilon_{i1},%
\ldots,\varepsilon_{iT})$ are independent and identically distributed across
individuals, with finite fourth moments. Within each individual, the
innovations have mean zero, are mutually uncorrelated, and are orthogonal to
$\eta_i$ and $Y_{i0}$. The initial outcome may be correlated with the
individual effect. Writing $\Delta Y_{it}=Y_{it}-Y_{i,t-1}$, the usual
lagged-level moment restrictions of \citet{AB} yield moment functions of the
form
\begin{equation}  \label{eq:dp-linear-moments}
Y_{is}\bigl(\Delta Y_{it}-\rho\Delta Y_{i,t-1}\bigr), \qquad
t=2,\ldots,T,\quad s=0,\ldots,t-2.
\end{equation}
The same assumptions also imply the quadratic moment restrictions of %
\citet{ahnschmidt1995}, with moment functions of the form
\begin{equation}  \label{eq:dp-quadratic-moments}
\bigl(Y_{iT}-\rho Y_{i,T-1}\bigr) \bigl(\Delta Y_{it}-\rho\Delta Y_{i,t-1}\bigr),
\qquad t=2,\ldots,T-1.
\end{equation}
Stacking (\ref{eq:dp-linear-moments}) and (\ref{eq:dp-quadratic-moments})
gives $g_i(\rho)\in\mathbb{R}^r$, with $r=T(T-1)/2 +T-2$. Although the model
is linear in $\rho$, these moment functions are polynomial of degree at most
two, corresponding to $d=1$ and $J=2$ in (\ref{eq:17}).\exampleqed
\end{example}

\newpage
Returning to the general polynomial specification (\ref{eq:17}), the sample
mean and second-moment matrix take the forms
\begin{equation*}
\bar g(\theta) =\sum_{|\alpha|\leq J}\bar c_\alpha\theta^\alpha, \quad \text{and} \quad
\widehat\Omega(\theta) =\sum_{|\alpha|\leq 2J}S_\alpha\theta^\alpha,
\end{equation*}
where the $r\times1$ coefficients of $\bar g$ and the $r\times r$
coefficients of $\widehat\Omega$ are given by
\begin{equation*}
\bar c_\alpha=\frac1n\sum_{i=1}^n c_{i,\alpha}, \quad \text{and} \quad
S_\alpha=\frac1n\sum_{i=1}^n
\sum_{\beta+\gamma=\alpha}c_{i,\beta}c_{i,\gamma}^{\prime }.
\end{equation*}
Coefficients $c_{i,\alpha}$ and $\bar c_\alpha$ with negative indices or
total degree exceeding $J$ are understood to be zero, as are coefficients $%
S_\alpha$ with negative indices or total degree exceeding $2J$. Substituting
these expressions into (\ref{eq:6}), we obtain a matrix polynomial of degree
at most $2J$ for each $L_j(\theta)$. Writing $s=2J$ and letting $e_j$ denote
the $j$th standard basis vector in $\mathbb{R}^d$, its coefficient matrices
are
\begin{equation}  \label{eq:polynomial-coefficients}
L_{j,\alpha} =
\begin{pmatrix}
S_\alpha & 0 & \bar c_\alpha \\
(\alpha_j+1)S_{\alpha+e_j} & S_\alpha & (\alpha_j+1)\bar c_{\alpha+e_j} \\
(\alpha_j+1)\bar c_{\alpha+e_j}^{\prime } & \bar c_\alpha^{\prime } & 0%
\end{pmatrix}%
, \qquad j=1,\ldots,d,\quad |\alpha|\leq s.
\end{equation}
Each matrix has order $2r+1$. Given these coefficients, Proposition~\ref{NEP}
yields the following polynomial eigenvalue characterization of the CUE
first-order conditions.

\begin{corollary}[Polynomial Eigenvalue Characterization of CUE]
\label{prop:polynomial-nep} Under the polynomial moment specification \eqref{eq:17}, a parameter $\theta\in\Theta$ satisfies the CUE first-order
conditions $\partial_j\widehat Q(\theta)=0$ for every $j=1,\ldots,d$ if and only if $%
\theta$ is an eigenvalue tuple of the polynomial multiparameter eigenvalue
problem
\begin{equation}  \label{eq:18}
\left( \sum_{|\alpha|\leq s}L_{j,\alpha}\theta^\alpha \right)v_j=0, \qquad
j=1,\ldots,d,
\end{equation}
where $L_{j,\alpha}$ are the coefficient matrices defined in \eqref{eq:polynomial-coefficients}. Each associated eigenvector $v_j$ can be
uniquely normalized to have final coordinate equal to one, in which case $%
v_j=(\lambda(\theta)^{\prime },\partial_j\lambda(\theta)^{\prime
},1)^{\prime }$.
\end{corollary}

Corollary~\ref{prop:polynomial-nep} extends the quadratic eigenvalue
characterization in Corollary~\ref{QEP} to polynomial moment restrictions of
arbitrary degree. This connects our characterization to the broader
literature on polynomial eigenvalue problems, with the scalar-parameter
theory discussed by \citet{matrixpoly} and \citet{mackeymackeytisseur2015},
and numerical methods for the general multiparameter case developed by %
\citet{graftownsend2025}. The linearization approach discussed in Section~%
\ref{sec:linear} is not restricted to degree two, with constructions for
higher-degree matrix polynomials studied by \citet{mackeyetal2006}. We now
return to our dynamic panel example to illustrate how its quadratic moments
produce a quartic eigenvalue problem.

\begin{continuedexample}{ex:dynamic-panel}{Dynamic Panel, cont.}
Expanding the quadratic moment functions in (\ref{eq:dp-quadratic-moments})~gives
\begin{equation*}
\begin{aligned} &\bigl(Y_{iT}-\rho Y_{i,T-1}\bigr) \bigl(\Delta Y_{it}-\rho\Delta
Y_{i,t-1}\bigr)\\ &\quad=Y_{iT}\Delta Y_{it} -\rho\bigl(Y_{iT}\Delta
Y_{i,t-1}+Y_{i,T-1}\Delta Y_{it}\bigr) +\rho^2Y_{i,T-1}\Delta Y_{i,t-1}.
\end{aligned}
\end{equation*}
These three coefficients, together with $Y_{is}\Delta Y_{it}$, $%
-Y_{is}\Delta Y_{i,t-1}$, and zero for each linear moment in (\ref%
{eq:dp-linear-moments}), determine the corresponding entries of $c_{i,0}$, $%
c_{i,1}$, and $c_{i,2}$. Thus,
\begin{equation*}
g_i(\rho)=c_{i,0}+\rho c_{i,1}+\rho^2c_{i,2}, \qquad
\widehat\Omega(\rho)=S_0+\rho S_1+\rho^2S_2+\rho^3S_3+\rho^4S_4,
\end{equation*}
with the sample coefficients defined above. By Corollary~\ref%
{prop:polynomial-nep}, the solutions to the CUE first-order condition are
precisely the eigenvalues in $(-1,1)$ of the quartic eigenvalue problem
\begin{equation}  \label{eq:dp-quartic}
\bigl(L_0+\rho L_1+\rho^2L_2+\rho^3L_3+\rho^4L_4\bigr)v=0, \qquad v\ne0,
\end{equation}
where, for $k=0,\ldots,4$,
\begin{equation*}
L_k=
\begin{pmatrix}
S_k & 0 & \bar c_k \\
(k+1)S_{k+1} & S_k & (k+1)\bar c_{k+1} \\
(k+1)\bar c_{k+1}^{\prime } & \bar c_k^{\prime } & 0%
\end{pmatrix}%
,
\end{equation*}
taking $\bar c_k=0$ for $k>2$ and $S_k=0$ for $k>4$. Each coefficient matrix
has order $2r+1$, and the associated eigenvector can be uniquely normalized
as $v=(\lambda(\rho)^{\prime },\partial_\rho\lambda(\rho)^{\prime
},1)^{\prime }$. Thus, increasing $T$ increases the number of moments and
the matrix order, but leaves the quartic structure unchanged.\exampleqed
\end{continuedexample}

The polynomial eigenvalue problem (\ref{eq:18}) can be linearized by
extending the construction used for the quadratic case in Section~\ref%
{sec:linear}. For each monomial $\theta^\beta$ with
$1\leq|\beta|\leq s-1$, we append the block $\theta^\beta v_j$ to $v_j$.
We link each new block to a block of lower degree using equations linear
in $\theta$.
To describe this construction, recall that $m=2r+1$ and let
\begingroup
\setlength{\abovedisplayskip}{4pt}
\setlength{\belowdisplayskip}{4pt}
\begin{equation*}
\mathcal{B}= \left\{ \beta\in\mathbb{Z}_{\geq0}^d:|\beta|\leq s-1 \right\},
\qquad q=|\mathcal{B}|=\binom{d+s-1}{d}.
\end{equation*}
\endgroup
Order the elements of $\mathcal{B}$ with the zero multi-index first. For
every nonzero multi-index $\alpha$, let $k(\alpha)$ denote the first
coordinate for which $\alpha_k>0$, specifying which parameter is used to
relate each monomial to one of lower degree. With this notation, we can
now extend the linearization in Proposition~\ref{GEP} to polynomial moment
restrictions of arbitrary degree, as the following proposition establishes.

\begin{proposition}[Linear Multiparameter Eigenvalue Characterization of
Polynomial CUE]
\label{prop:polynomial-gep} Under the polynomial moment specification \eqref{eq:17}, a parameter $\theta\in\Theta$ satisfies the CUE first-order
conditions $\partial_j\widehat Q(\theta)=0$ for every $j=1,\ldots,d$ if and only if $%
\theta$ is an eigenvalue tuple of the linear multiparameter eigenvalue
problem
\begin{equation}  \label{eq:19}
\left( M_j-\sum_{k=1}^d\theta_kN_{jk} \right)u_j=0, \qquad j=1,\ldots,d,
\end{equation}
where the coefficient matrices are
\begin{equation*}
M_j=
\begin{pmatrix}
L_{j,0} &
\begin{matrix}
\cdots & L_{j,\beta} & \cdots%
\end{matrix}
\\
0 & I_{m(q-1)}%
\end{pmatrix}%
, \quad \text{and} \quad N_{jk}=
\begin{pmatrix}
-D_{jk} \\
E_k%
\end{pmatrix}%
.
\end{equation*}
The block columns are indexed by $\mathcal{B}$, and the lower block rows by $%
\mathcal{B}\setminus\{0\}$. The upper block row of $M_j$ contains the
coefficients $L_{j,\beta}$ in the chosen order. The matrices $D_{jk}$ and $%
E_k$ are defined by
\begin{equation*}
(D_{jk})_\beta=
\begin{cases}
L_{j,\beta+e_k}, & |\beta|=s-1\text{ and }k(\beta+e_k)=k, \\
0, & \text{otherwise},%
\end{cases}%
\end{equation*}
\begin{equation*}
\text{and}\quad
(E_k)_{\beta,\gamma}=
\begin{cases}
I_m, & \beta=\gamma+e_k\text{ and }k(\beta)=k, \\
0, & \text{otherwise}.%
\end{cases}%
\end{equation*}
Each associated eigenvector $u_j\in\mathbb{C}^{mq}$ can be uniquely
normalized so that the last coordinate of its first $m$-dimensional block
equals one, in which case $u_j=\func{col}_{\beta\in\mathcal{B}}(\theta^\beta
v_j)$, with $v_j=(\lambda(\theta)^{\prime
},\partial_j\lambda(\theta)^{\prime },1)^{\prime }$.
\end{proposition}

Proposition~\ref{prop:polynomial-gep} therefore allows us to implement the
characterization of CUE in Theorem~\ref{thm:cue} through a linear
multiparameter eigenvalue problem even when the moment restrictions are
nonlinear polynomials. As in the linear case, its finite real eigenvalue
tuples in $\Theta$ identify all candidate minimizers, while the first $r$
entries of their associated normalized eigenvectors recover $\lambda(\theta)$%
. Whenever these tuples can be enumerated and the CUE minimum is attained,
comparing the corresponding criterion values $-\lambda(\theta)'\bar g(\theta)/2$
yields the continuously updating estimator without
requiring an approximation of the moment functions. To illustrate this
procedure, we return to our scalar dynamic panel example, whose quartic
eigenvalue problem admits a particularly simple generalized eigenvalue
representation.

\newpage
\begin{continuedexample}{ex:dynamic-panel}{Dynamic Panel, cont.}
Using the coefficient matrices $L_0,\ldots,L_4$ obtained in the quartic
representation (\ref{eq:dp-quartic}), define
\begin{equation*}
M=
\begin{pmatrix}
L_0 & L_1 & L_2 & L_3 \\
0 & I_m & 0 & 0 \\
0 & 0 & I_m & 0 \\
0 & 0 & 0 & I_m%
\end{pmatrix}%
, \quad \text{and} \quad N=
\begin{pmatrix}
0 & 0 & 0 & -L_4 \\
I_m & 0 & 0 & 0 \\
0 & I_m & 0 & 0 \\
0 & 0 & I_m & 0%
\end{pmatrix}%
.
\end{equation*}
By Proposition~\ref{prop:polynomial-gep}, the quartic eigenvalue problem (%
\ref{eq:dp-quartic}) is exactly equivalent to the generalized eigenvalue
problem
\begin{equation}  \label{eq:dp-pencil}
(M-\rho N)u=0, \qquad u\ne0,
\end{equation}
where $u=(v',\rho v',\rho^2v',\rho^3v')'$.
This problem has order $4(2r+1)$, and its finite real eigenvalues in $(-1,1)$
are precisely the solutions to the CUE first-order condition. Normalize
$u$ so that the last coordinate of its first $m$-dimensional
block equals one. The first $r$ entries then recover $\lambda(\rho)$, allowing
the criterion value $\widehat Q(\rho)=-\lambda(\rho)'\bar g(\rho)/2$ to be
evaluated at each candidate. Whenever the CUE minimum is attained, selecting
the eigenvalues yielding the smallest of these values gives the continuously
updating estimator, as established by Theorem~\ref{thm:cue}.\exampleqed
\end{continuedexample}

As in the quadratic case discussed in Section~\ref{sec:linear}, standard
QZ-based routines can be used to solve the scalar generalized eigenvalue
problem (\ref{eq:dp-pencil}). For models with vector parameters, the general
linearized problem can instead be treated using the specialized
multiparameter eigensolvers discussed in that section. Allowing for
nonlinear polynomial moment restrictions therefore leads to
higher-dimensional linear eigenvalue problems, which can nevertheless still
be solved using the same numerical techniques as in the linear case.

The polynomial structure of the moment functions also allows us to extend
the generalized eigenvalue characterizations of AR and LM inference
developed in Section~\ref{sec:linear}. As before, we begin with AR inference.
Consider a scalar parameter and fix $c>0$. Substituting the polynomial
expressions for $\bar g(\theta)$ and $\widehat\Omega(\theta)$ into
\eqref{eq:level-matrix}, we obtain
\begin{equation}  \label{eq:polynomial-level}
\left[ \sum_{k=0}^{2J} \left( cS_k- \sum_{\substack{ 0\leq a,b\leq J  \\ %
a+b=k }} \bar c_a\bar c_b^{\prime }\right)\theta^k \right]z=0,
\end{equation}
where $z\in\mathbb{R}^r\setminus\{0\}$. The coefficient matrix has degree at
most $2J$, as in the polynomial problem used for estimation, but its order
is $r$ rather than $2r+1$. An exact linearization of (\ref%
{eq:polynomial-level}), similar to that used for point estimation, gives the
following generalized eigenvalue characterization of criterion levels for
polynomial moment restrictions.

\newpage
\begin{proposition}[Generalized Eigenvalue Characterization of Polynomial
Criterion Levels]
\label{cor:polynomial-confidence} Under the polynomial moment specification \eqref{eq:17}, fix $c>0$ and suppose that $2\widehat Q$ is not identically equal to $c$%
. A parameter $\theta\in\Theta\subseteq\mathbb{R}$ satisfies $2\widehat Q(\theta)=c$
if and only if $\theta$ is an eigenvalue of the generalized eigenvalue
problem
\begin{equation}  \label{eq:polynomial-level-gep}
\bigl(M_c^{\mathrm{AR}}-\theta N_c^{\mathrm{AR}}\bigr)w=0, \qquad w\in\mathbb{C}^{2Jr}\setminus\{0\},
\end{equation}
where
\begin{equation*}
M_c^{\mathrm{AR}}=
\begin{pmatrix}
cS_0-\bar c_0\bar c_0^{\prime } &
\begin{matrix}
\cdots & cS_k-\displaystyle\sum_{\substack{ 0\leq a,b\leq J  \\ a+b=k}} \bar
c_a\bar c_b^{\prime } & \cdots%
\end{matrix}
\\
0 & I_{(2J-1)r}%
\end{pmatrix}%
,\;\text{and}\;
N_c^{\mathrm{AR}}=
\begin{pmatrix}
0 & -cS_{2J}+\bar c_J\bar c_J^{\prime } \\
I_{(2J-1)r} & 0%
\end{pmatrix}%
.
\end{equation*}
The upper block row of $M_c^{\mathrm{AR}}$ contains the coefficients with indices $%
k=0,\ldots,2J-1$ in increasing order. Each associated eigenvector has the
form $w=(z',\theta z',\ldots,\theta^{2J-1}z')'$ and can
be uniquely normalized by $z^{\prime }\bar g(\theta)=-c$, in which case $%
z=\lambda(\theta)$. There are at most $2Jr$ distinct eigenvalues in $\Theta$.
\end{proposition}

Turning to LM inference, notice that under the polynomial moment
specification \eqref{eq:17}, the sample moment derivative and the
cross-moment matrix take the forms
\begin{equation}\label{eq:poly-lm-moments}
\partial_\theta\bar g(\theta)=\sum_{k=0}^{J-1}(k+1)\bar c_{k+1}\theta^k,
\qquad
\widehat\Gamma(\theta)=\sum_{k=0}^{2J-1}T_k\theta^k,
\end{equation}
where
\begin{equation}\label{eq:poly-lm-cross}
T_k=\frac1n\sum_{i=1}^n
\sum_{\substack{1\leq a\leq J,\ 0\leq b\leq J\\a+b=k+1}}
a\,c_{i,a}c_{i,b}'.
\end{equation}
Substituting these expressions into \eqref{eq:lm-lifted-nep}, we obtain the
polynomial eigenvalue problem
\begin{equation}\label{eq:poly-lm-level}
\left(\sum_{k=0}^{2J}K_k^{\mathrm{LM}}\theta^k\right)v=0,
\end{equation}
where $K_k^{\mathrm{LM}}$ denotes the coefficient of $\theta^k$ in
$\mathcal L_c^{\mathrm{LM}}(\theta)$, with explicit expressions
provided in Section~S-1 of the online supplement. Importantly,
the resulting matrix polynomial has degree at most $2J$, just as those
obtained for estimation and AR inference, although its order is now $4r+2$.
An exact linearization analogous to that of
Proposition~\ref{cor:polynomial-confidence} therefore gives the following
result.

\newpage
\begin{corollary}[Generalized Eigenvalue Characterization of Polynomial LM Levels]
\label{cor:poly-lm}
Under the polynomial moment specification \eqref{eq:17} and the covariance
specification introduced at the end of Section~\ref{sec:nep}, suppose that
the assumptions of Proposition~\ref{prop:lm-level} hold. Fix $c>0$ and
suppose that $\operatorname{LM}$ is not identically equal to $c$. A
parameter $\theta\in\Theta\subseteq\mathbb R$ satisfies
$\operatorname{LM}(\theta)=c$ if and only if $\theta$ is an eigenvalue of
the generalized eigenvalue problem
\begin{equation}\label{eq:poly-lm-gep}
\bigl(M_c^{\mathrm{LM}}-\theta N_c^{\mathrm{LM}}\bigr)w=0,\qquad
w\in\mathbb C^{2J(4r+2)}\setminus\{0\},
\end{equation}
where, writing $p=4r+2$,
\begin{equation*}
M_c^{\mathrm{LM}}=\begin{pmatrix}
K_0^{\mathrm{LM}}&\begin{matrix}
K_1^{\mathrm{LM}}&\cdots&K_{2J-1}^{\mathrm{LM}}
\end{matrix}\\
0&I_{(2J-1)p}
\end{pmatrix},
\quad\text{and}\quad
N_c^{\mathrm{LM}}=\begin{pmatrix}
0&-K_{2J}^{\mathrm{LM}}\\
I_{(2J-1)p}&0
\end{pmatrix}.
\end{equation*}
Each associated eigenvector has the form
$w=(v',\theta v',\ldots,\theta^{2J-1}v')'$ and can be uniquely normalized
so that $v_6=1$ in the notation of \eqref{eq:lm-lifted-nep}. There are at
most $8Jr-4$ distinct eigenvalues in $\Theta$.
\end{corollary}

Together with Theorem~\ref{thm:confidence} and
Corollary~\ref{cor:lm-confidence}, Proposition~\ref{cor:polynomial-confidence}
and Corollary~\ref{cor:poly-lm} allow us to follow the same steps described
in Section~\ref{sec:linear} to construct AR and LM confidence sets under
polynomial moment restrictions. In step 1, use the generalized eigenvalue
problems in Proposition~\ref{cor:polynomial-confidence} and
Corollary~\ref{cor:poly-lm} for AR and LM inference, respectively.
Steps 2 and 3 are unchanged.

As in the linear case, the generalized eigenvalue problem used for AR
inference has order $2Jr$, compared with $2J(2r+1)$ for scalar point
estimation and $4J(2r+1)$ for LM inference. Thus, allowing for higher-degree
polynomial moments increases the dimensions of all three problems
proportionally, preserving their relative matrix orders. We now return to
our dynamic panel example to illustrate both confidence-set constructions.

\begin{continuedexample}{ex:dynamic-panel}{Dynamic Panel, cont.}
For the quadratic moment functions in our dynamic panel data model, the
polynomial eigenvalue problem (\ref{eq:polynomial-level}) becomes simply
\begin{equation}  \label{eq:dp-level}
\Bigl[ c\bigl(S_0+\rho S_1+\rho^2S_2+\rho^3S_3+\rho^4S_4\bigr) -\bigl(\bar
c_0+\rho\bar c_1+\rho^2\bar c_2\bigr) \bigl(\bar c_0+\rho\bar c_1+\rho^2\bar
c_2\bigr)^{\prime }\Bigr]z=0.
\end{equation}
Collecting powers of $\rho$ gives $\bigl(K_0^{\mathrm{AR}}+\rho
K_1^{\mathrm{AR}}+\rho^2K_2^{\mathrm{AR}}+\rho^3K_3^{\mathrm{AR}}+\rho^4K_4^{\mathrm{AR}}\bigr)z=0$, where
\begin{equation*}
\begin{gathered}
K_0^{\mathrm{AR}}=cS_0-\bar c_0\bar c_0',\qquad K_1^{\mathrm{AR}}=cS_1-\bar c_0\bar c_1'-\bar c_1\bar c_0',\\
K_2^{\mathrm{AR}}=cS_2-\bar c_0\bar c_2'-\bar c_1\bar c_1' -\bar c_2\bar c_0',\\
K_3^{\mathrm{AR}}=cS_3-\bar c_1\bar c_2'-\bar c_2\bar c_1',\qquad K_4^{\mathrm{AR}}=cS_4-\bar c_2\bar c_2'.
\end{gathered}
\end{equation*}
The generalized eigenvalue problem (\ref{eq:polynomial-level-gep}) then
takes the form
\begin{equation}  \label{eq:dp-level-gep}
\bigl(M_c^{\mathrm{AR}}-\rho N_c^{\mathrm{AR}}\bigr)w=0,
\end{equation}
where $w=(z',\rho z',\rho^2z',\rho^3z')'\ne0$ and
\begin{equation*}
M_c^{\mathrm{AR}}=
\begin{pmatrix}
K_0^{\mathrm{AR}} & K_1^{\mathrm{AR}} & K_2^{\mathrm{AR}} & K_3^{\mathrm{AR}} \\
0 & I_r & 0 & 0 \\
0 & 0 & I_r & 0 \\
0 & 0 & 0 & I_r%
\end{pmatrix}%
, \qquad N_c^{\mathrm{AR}}=
\begin{pmatrix}
0 & 0 & 0 & -K_4^{\mathrm{AR}} \\
I_r & 0 & 0 & 0 \\
0 & I_r & 0 & 0 \\
0 & 0 & I_r & 0%
\end{pmatrix}%
.
\end{equation*}
This problem has order $4r$. With $c=q_{r,1-\alpha}/n$, its finite real
eigenvalues in $(-1,1)$ supply the level crossings needed to construct the
confidence set in Theorem~\ref{thm:confidence}.
For LM inference, the quadratic structure of the moment functions gives
\begin{equation}\label{eq:dp-lm-moments}
\partial_\rho\bar g(\rho)=\bar c_1+2\rho\bar c_2,\qquad
\widehat\Gamma(\rho)=T_0+\rho T_1+\rho^2T_2+\rho^3T_3,
\end{equation}
where
\begin{equation*}
\begin{aligned}
T_0&=\frac1n\sum_i c_{i,1}c_{i,0}',&
T_1&=\frac1n\sum_i(c_{i,1}c_{i,1}'+2c_{i,2}c_{i,0}'),\\
T_2&=\frac1n\sum_i(c_{i,1}c_{i,2}'+2c_{i,2}c_{i,1}'),&
T_3&=\frac2n\sum_i c_{i,2}c_{i,2}'.
\end{aligned}
\end{equation*}
Substitution into \eqref{eq:lm-lifted-nep} therefore yields a quartic
eigenvalue problem, as in the preceding characterizations of estimation and
AR inference. By Corollary~\ref{cor:poly-lm}, this problem can be exactly
linearized as a generalized eigenvalue problem of order $8(2r+1)$. With
$c=q_{1,1-\alpha}$, its finite real eigenvalues in $(-1,1)$ supply the
level crossings needed to construct the LM confidence set in
Corollary~\ref{cor:lm-confidence}.\exampleqed
\end{continuedexample}

Finally, we illustrate the estimation and inference procedures implied by
Propositions~\ref{prop:polynomial-gep} and~\ref{cor:polynomial-confidence}
and Corollary~\ref{cor:poly-lm}
for our running dynamic panel data model. To generate the sample, we draw $%
\eta_i,\nu_i,\varepsilon_{i1},\ldots,\varepsilon_{iT}$ independently across
individuals and mutually independently from $N(0,1)$, set $%
Y_{i0}=\eta_i+\nu_i$, and generate the remaining outcomes recursively from
the model with $\rho_0=0.8$. We take $n=120$ and $T=15$, which gives 105
linear and 13 quadratic moments, for a total of $r=118$. The results are
reported in Figure~\ref{fig:dp-objectives}.

For estimation, the generalized eigenvalue problem (\ref{eq:dp-pencil}) has
order 948 and yields eleven validated critical points in $(-1,1)$,
comprising five local minima and six local maxima. Comparing their criterion
values as in Theorem~\ref{thm:cue} identifies the global minimizer $%
\widehat\rho\approx0.505779$, marked in panel (a).

\endgroup
\begin{figure}[p]
\centering
\includegraphics[width=\textwidth]{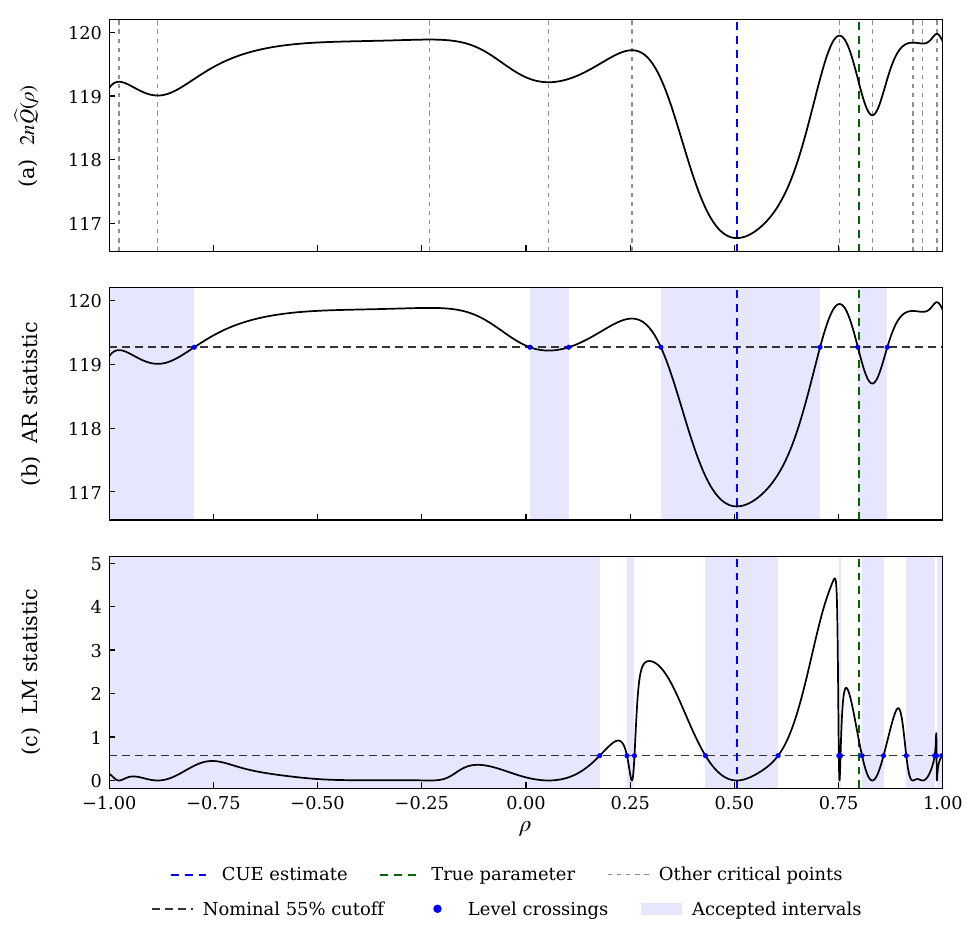}
\caption{CUE estimation and inference in the dynamic panel data model,
computed using the linearized eigenvalue constructions of
Propositions~\protect\ref{prop:polynomial-gep}
and~\protect\ref{cor:polynomial-confidence} and
Corollary~\protect\ref{cor:poly-lm}. All panels use the same simulated
sample, with $n=120$, $T=15$, and $r=118$. In each panel, the dashed
vertical lines mark the CUE estimate in blue and the true parameter
value $\rho_0=0.8$ in dark green. Panel~(a) displays
the scaled CUE criterion $2n\widehat Q(\protect\rho)$, with dashed gray vertical lines marking the other
critical points. Panels (b) and (c)
display the AR and LM statistics, respectively, together with their nominal
55\% confidence sets. The horizontal dashed lines mark the corresponding
critical values, blue dots identify the level crossings recovered using QZ,
and the shaded regions indicate the accepted intervals in $(-1,1)$.}
\label{fig:dp-objectives}
\end{figure}
\clearpage

\begingroup
\setlength{\abovedisplayskip}{5pt plus 1pt minus 2pt}
\setlength{\belowdisplayskip}{5pt plus 1pt minus 2pt}
For AR inference, setting $c=q_{118,0.55}/120$ gives the nominal 55\%
confidence set displayed in panel (b). The corresponding generalized
eigenvalue problem \eqref{eq:dp-level-gep} has order 472 and yields seven
level crossings in $(-1,1)$, which, together with criterion evaluations
between successive endpoints, determine the four disjoint intervals
\begin{equation*}
\mathcal C^{\mathrm{AR}}_{0.55}\approx
(-1,\,-0.7957]\cup[0.0094,\,0.1025]
\cup[0.3236,\,0.7056]\cup[0.7962,\,0.8668].
\end{equation*}
For LM inference, setting $c=q_{1,0.55}$ gives the confidence set displayed
in panel (c). The corresponding generalized eigenvalue problem has order
1,896 and yields thirteen level crossings in $(-1,1)$, determining seven
disjoint intervals.
As \eqref{eq:lm-cue} implies, the LM confidence set in panel (c) contains
all eleven critical points in panel (a), including the six local maxima.
The AR confidence set in panel (b) excludes five of those six maxima.\par
\endgroup

\titlespacing*{\section}{0pt}{1.2ex plus .3ex minus .2ex}{.5ex plus .1ex}
\section{Conclusion}

\label{sec:conclusion}

This paper develops an eigenvalue-based approach to CUE estimation and
inference, providing an alternative to direct numerical search over a
potentially irregular criterion. Building on the quadratic GEL representation
of CUE studied by \citet{neweysmith2004}, we express the CUE first-order
conditions as a nonlinear multiparameter eigenvalue problem. Related
eigenvalue characterizations allow us to construct weak-identification-robust
confidence sets for scalar parameters by inverting either the AR or the LM
statistic, without first computing a CUE estimate.

An attractive feature of these characterizations is that they allow us to
draw directly on the active and fast-growing literature on numerical
methods for nonlinear eigenvalue problems. In particular, for linear and
polynomial moment restrictions, the resulting eigenvalue problems admit
exact linearizations, with off-the-shelf implementations available. As our
running examples illustrate, a single eigenvalue computation can identify
the global minimum of a highly irregular criterion or recover an entire
confidence set consisting of several disjoint intervals. We hope that, by
addressing a longstanding computational obstacle, these methods will help
make the theoretical advantages of CUE more accessible in applied work.

Finally, we note that the continuously updating estimator is but one
member of the broader class of GEL estimators discussed in
Section~\ref{sec:adversarial}. In particular, it corresponds to the
quadratic specification of the Cressie--Read family, which also encompasses
empirical likelihood and exponential tilting as particular cases. A natural
direction for future research is to investigate whether other members of
this family admit analogous nonlinear eigenvalue characterizations. Related
eigenvalue methods may also prove useful for inverting the CLR test,
particularly in light of its attractive power properties and the fact that
its computation in linear IV models already involves minimizing the CUE
criterion.

\titlespacing*{\section}{0pt}{2ex plus 1ex minus .2ex}{1ex plus .2ex}
\bibliographystyle{plainnat}
\bibliography{references}

\end{document}